\documentclass[fleqn,usenatbib]{mnras}

\usepackage{newtxtext,newtxmath}

\usepackage[T1]{fontenc}

\DeclareRobustCommand{\VAN}[3]{#2}
\let\VANthebibliography\thebibliography
\def\thebibliography{\DeclareRobustCommand{\VAN}[3]{##3}\VANthebibliography}

\usepackage{graphicx}	
\usepackage{amsmath}	

\usepackage{pdflscape}

\title[\texttt{DIFFLIRT}: real-time transient imaging]{\texttt{DIFFLIRT}: a real-time fast imaging pipeline for low-latency transient searches with LOFAR/EuroFlash}

\author[L. P. Zwaan et al.]{
L. P. Zwaan,$^{1,2}$\thanks{E-mail: l.p.zwaan@uva.nl}
A. Rowlinson,$^{1,2}$
J. W. T. Hessels$^{1,2,3,4}$
A. R. Offringa,$^{2,5}$
M. Veldhuis,$^{2}$
\newauthor
R. Anna-Thomas,$^{1,2}$
D. Kuiper,$^{1}$
V.N. Pandey,$^{2}$
I. Pastor-Marazuela$^{1,2}$
S. Ranguin,$^{1}$ \\
$^{1}$Anton Pannekoek Institute, University of Amsterdam, Postbus 94249, NL-1090 GE Amsterdam, the Netherlands\\
$^{2}$Netherlands Institute for Radio Astronomy (ASTRON), PO Box 2, NL-7990 AA Dwingeloo, the Netherlands\\
$^{3}$Department of Physics, McGill University, 3600 rue University, Montreal, QC H3A 2T8,
Canada\\
$^{4}$Trottier Space Institute at McGill, McGill University, 3550 University Street, Montreal, QC
H3A 2A7, Canada\\
$^{5}$Kapteyn Astronomical Institute, P.O. Box 800, NL-9700 AV Groningen, the Netherlands\\
}

\date{Accepted XXX. Received YYY; in original form ZZZ}

\pubyear{\the\year{}}

\begin{document}
\label{firstpage}
\pagerange{\pageref{firstpage}--\pageref{lastpage}}
\maketitle

\begin{abstract}
We present \texttt{DIFFLIRT}: Difference LOFAR Imaging for Real-time Transients, a real-time imaging and transient search pipeline. \texttt{DIFFLIRT} is aimed at a relatively under-explored part of parameter space, targeting transients with second to minutes timescales, such as the emerging class of long-period transients, pulsars with broad pulses and fast radio bursts. Real-time data processing allows low-latency detections, facilitating rapid follow-up of active sources. \texttt{DIFFLIRT} will run commensally on all LOFAR2.0 (the recent upgrade of the Low-Frequency Array) observations, utilizing the new EuroFlash backend. The fully commensal approach ensures thousands of observing hours per year. It is sensitive to transients with a duration of seconds to minutes with a flux-density threshold of $\sim250$\,mJy at 150\,MHz. Combined with the high time resolution (1\,s) and large field-of-view ($50\,\mathrm{deg}^2$ imaged) of LOFAR, \texttt{DIFFLIRT} has a unique position in the radio transient landscape. A 5-h buffer of raw voltages from all LOFAR stations facilitates detailed offline analysis, providing high time, frequency and angular resolution to localise sources to sub-arcsecond precision. By using the dense Core of LOFAR high-band antenna stations and taking the difference between consecutive images on 1-s up to 64-s timescales, compute-intensive dynamic (direction-dependent) calibration steps can be bypassed, while static, direction-independent calibration is already applied at station level in the real-time data. Residuals from subtracted images are searched for transient radio emission. In this paper, we describe the \texttt{DIFFLIRT} pipeline, showing it can run in real-time, and present results on simulated transients and detections of known astrophysical transients. 
\end{abstract}




\section{Introduction}
\label{sec:introduction}

The radio sky is a highly dynamic environment, filled with astrophysical objects that show variable and transient behaviour. Radio transients are among the most extreme events in the Universe. These events provide valuable insights into the physical processes that govern their progenitors, such as white dwarfs, neutron stars and magnetically active stars, and the environments they originate in \citep{petroff_fast_2022, murphy_dawes_2026}.

Radio transients can arise from incoherent or coherent emission mechanisms. Incoherent synchrotron emission has a maximum brightness temperature $T_b \lesssim 10^{12}$ K, due to inverse Compton cooling \citep{readhead_equipartition_1994}. Incoherent emission is a summation of radiation from individual accelerated particles. Incoherent transient sources are typically detected in the image-domain, as they vary on relatively long ($\ge1$ min) timescales \citep{fender_radio_2011}. Transients with a brightness temperature $T_b \gtrsim 10^{12}$ K are typically due to coherent emission, with the emission due to the acceleration of particles in phase. Coherent transients generally emit on shorter ($\le1$s) timescales and have historically been detected in time-domain (beam-formed) searches \citep{fender_radio_2011}. Radio transients that emit on second-to-minute timescales occupy a part of parameter space that falls in-between the time-domain and image-domain. Therefore, the second-to-minute timescale range is relatively under-explored. Probing under-explored parts of parameter space has proven to be a successful way of discovering new types of transients. Several transient events, such as pulsars and fast radio bursts (FRBs) have been discovered serendipitously in this way \citep{hewish_observation_1968, lorimer_bright_2007}.

The most recently discovered examples of this are long-period transients \citep[LPTs;][]{hurley-walker_radio_2022}. The LPTs produce coherent, highly polarised radio bursts with durations on the order of seconds to minutes and have periodicities on the order of minutes to hours. For most LPTs, rotational energy is not enough to explain their luminosity, implying contributions of magnetic fields and/or binary interactions. The emission properties of LPTs are heterogeneous and they likely originate from different types of astrophysical sources \citep{rea_long_2026}. Depending on the definition of an LPT, at the time of writing, $\sim$16 LPTs have been discovered\footnote{See also \url{https://vast-survey.org/LPTs/} and \url{https://lpt.mwa-image-plane.cloud.edu.au/published/tables/1}.}.

\begin{table}
    \centering
    \caption{Terminology used throughout this paper.}
    \label{tab:terminology}
    \begin{tabular}{p{2.5cm}p{5.5cm}}
    \hline
    Term & Meaning \\ \hline
    Image-based search & Transient search in interferometric images, by correlating station data, to identify sources that appear, disappear, or vary between image epochs. \\
    Beam-formed search & Transient search in high time-resolution time series, by creating beams (coherent or incoherent) in one or more targeted directions. \\
    Fast imaging & Creating images at $\lesssim$ minute timescales. \\
    Model-subtraction image & Image of calibrated visibilities minus sky model. \\
    Difference image & Residual from two subtracted consecutive images. \\
    Tile beam & Directional sensitivity pattern of a single LOFAR HBA tile, consisting of 4x4 dipoles. \\
    Station beam / \newline primary beam & Directional sensitivity pattern of the sum of all station elements, pointed anywhere within the wider element beam. \\
    Point Spread Function \newline (PSF) / dirty beam / synthesised beam & Image-plane response to a point source arising from the Fourier transform of the \textit{uv}-plane sampling function. Describes artefact pattern a point source would produce in a dirty image.
    \end{tabular}
\end{table}

In several cases, multi-wavelength follow-up observations have yielded important clues about the different (binary) nature of these systems. Two LPTs have an optical counterpart and are part of a compact binary system containing a white dwarf and main-sequence star, where magnetic interaction could possibly generate the radio emission \citep{hurley-walker_29_2024, deruiter_white_2025, rodriguez_spectroscopic_2025, mcsweeney_longperiod_2026}. Optical follow-up has also confirmed at least two LPTs to be magnetic cataclysmic variables \citep{anumarlapudi_askap_2025, mo_long_2026, rose_periodic_2026, knigge_longperiod_2026}. In addition, LPTs show different typical variation timescales, ranging from being active for three decades to becoming inactive or significantly fainter within months \citep{hurley-walker_longperiod_2023, wang_vaster_2026}. One LPT has an active phase window and changing polarisation properties between pulses \citep{bloot_strongly_2025, dong_chime_2025}. Most currently known LPTs are found close to the Galactic plane \citep{caleb_longperiod_2026}. This makes optical follow-up difficult because of absorption, hindering efforts to constrain their origin. The currently known sample of LPTs has been discovered over a broad range of radio frequencies (100\,MHz - 2\,GHz). Different radio frequency ranges probe sources with different spectral indices, potentially mapping to different astrophysical origins. In order to better understand this emerging population of transient radio sources, a larger sample is needed. \\

In addition to LPTs, several other types of sources are known or have been predicted to produce radio emission on these timescales at low frequencies. Fast radio bursts intrinsically emit on much shorter (sub-second) timescales \citep{petroff_fast_2022}. Due to dispersive delay, their bursts are smeared out in time at low frequency.  At LOFAR frequencies ($10 - 240$\,MHz), dispersion measures on the order of 10-100 $\mathrm{pc}\ \mathrm{cm}^{-3}$ induce dispersive delays on timescales of seconds to minutes. One FRB has been detected with LOFAR \citep[FRB~20180916B,][]{pleunis_lofar_2021, pastor-marazuela_chromatic_2021, gopinath_propagation_2023}. \citet{dipietrantonio_fast_2026} also claim an FRB detection at low-frequency in the image-plane with the MWA. Rotating radio transients (RRATs) typically emit on timescales shorter than a second \citep{mclaughlin_transient_2006}, but can still be detected in short-timescale images when bright enough \citep{law_rrat_2012}. An example of such a bright RRAT is PSR~J2108+5055, an extremely luminous sporadic pulsar discovered in CHIME's sidelobes \citep{dong_discovery_2026}. Slowly rotating pulsars with broad pulse profiles \citep[e.g.][]{tan_lofar_2018, caleb_discovery_2022, wang_discovery_2025} may also be detectable in short-timescale images, provided that their emission is present for a substantial fraction of the image integration time. In addition, intermittent pulsars may be detected when they transition into their radio-loud state. Radio stars can also be detected at MHz frequencies, emitting persistently or in bursts \citep{driessen_sydney_2024}. Stellar radio bursts can occur on minute timescales \citep{wang_radio_2023, callingham_Radio_2025, konijn_Occurrence_2025}. Stars can also produce rotationally-modulated radio emission from O- and B-type stars \citep{das_discovery_2022}. Some ultra-cool dwarfs do this as well \citep{rose_Periodic_2023}. In addition, interaction between a star and an exoplanet is predicted to emit radio emission at low frequencies, potentially on minute timescales \citep{tasse_detection_2026, vedantham_radio_2026}. \\

Radio transients on timescales of seconds to minutes are challenging to detect with both time-domain (beam-formed) searches and image-domain searches. Beam-formed searches are limited by red noise and broadband radio frequency interference (RFI), which can mimic or obscure second-to-minute-duration bursts \citep{michilli_singlepulse_2018, kuiper_tiedarray_2026}. Image-plane searches are computationally expensive, due to both the necessary calibration and the large number of trialled pixels associated with high imaging cadence. Nevertheless, several transient detection pipelines based on fast imaging ($\lessapprox$minute timescales) have been developed recently, targeting both archival data and real-time processing. Table~\ref{tab:pipeline_overview} contains a non-exhaustive overview.

Some of these are based on sky-model subtraction. Model visibilities are created from a longer observation, and then subtracted from individual sub-integrations. The model-subtracted visibilities are then imaged at short time intervals to reveal any transient or variable emission \citep{wang_radio_2023, fijma_new_2024, deruiter_transient_2024, horvath_long_2025, lee_searching_2025, smirnov_mining_2025, wang_vaster_2026}. An alternative to sky-model subtraction is to subtract visibilities of consecutive short integrations from each other, revealing rapidly varying radio sources \citep{caleb_emissionstateswitching_2024}. The same can be done in the image-plane \citep{kemp_imagebased_2024}. All of these methods rely on the data being properly calibrated for, e.g., complex antenna gains, clock offsets and delays, and ionospheric delays. In addition, detailed sky models need to be made, resulting in a compute-intensive approach. The computational costs associated with these methods make it currently unfeasible to analyse real-time data streams from large-N interferometers, such as LOFAR, at short timescales. Some interferometric arrays can use the fact that they are coplanar. In this case, the W-term (describing the deviation from coplanarity) can be neglected. Non-coplanar arrays with a large field-of-view demand a more compute intensive approach, accounting for the W-term, such as \texttt{WSClean} \citep{offringa_wsclean_2014}. When the W-term can be neglected, a computationally cheaper 2D inverse FFT can be used to create images directly from the visibilities. This approach is used by for example \citet{sherman_deep_2026} and \citet{sokolowski_hightime_2024}. Another transient search strategy is all-sky monitoring. All-sky monitors rely on fast-imaging strategies in order to be able to monitor the full sky continuously. An example is AARTFAAC \citep[Amsterdam ASTRON Radio Transients Facility And Analysis Centre,][]{prasad_aartfaac_2016}, which achieved real time imaging every second using 6 LOFAR stations. AARTFAAC is planned to be on-sky in an upgraded configuration again in 2027 (Zwaan et al., in preparation). Other examples include EPIC for the LWA \citep{kent_realtime_2019, krishnan_optimization_2023} and the OVRO-LWA array \citep{kosogorov_implementing_2025}, while other initiatives like a prototype for SKA-Low \citep{sokolowski_southernhemisphere_2021} are still in development phase. Processing the full sky at high time resolution comes at the cost of bandwidth and angular resolution. All-sky monitors are typically more suited to bright, rare transients. \\

Several pipelines that have been developed recently or that are in development, aim to detect second-to-minute timescale radio transients at low latency in the image-plane. VASTER (the fast version of the VAST, Variables and Slow Transients, pipeline) is part of the standard Australian SKA Pathfinder (ASKAP) data processing workflow since July 2025, and images most of the ASKAP survey project data on timescales of 15 minutes \citep{wang_vaster_2026}. ASKAP achieves a $31\,\mathrm{deg}^2$ instantaneous field-of-view at 800\,MHz \citep{hotan_australian_2021}. VASTER images residual visibilities after sky-model subtraction and searches for transients in these images. Creating a sky-model is the most computationally expensive step ($15-20$\,h for standard ASKAP processing; \citealt{an_optimized_2023}), and combined with limitations on the shared supercomputing facility, the typical latency of VASTER is on the order of a few days. In the first two weeks of operation, two new LPTs have been discovered, along with detections of several known pulsars, radio stars and scintillating AGN.
TRON (Transient Radio Observations for Newbies) is a fast imaging pipeline for MeerKAT \citep{smirnov_mining_2025}. It is currently used to mine archival data for transients, but the goal is to run it routinely on MeerKAT observations. TRON is designed to image at raw correlator time resolution ($2-8$\,s, depending on the observing mode), and to conduct automatic searches for transient and variable radio sources. MeerKAT has an instantaneous field-of-view at 1.4\,GHz of $1\,\mathrm{deg}^2$ \citep{jonas_meerkat_2016}. TRON requires a conventional procedure, followed by self-calibration and optionally direction-dependent calibration. The inputs to the pipeline consist of a deep image and model-subtracted visibilities. TRON then performs high-time-cadence imaging, smoothing to longer timescales and candidate detection with \texttt{Breifast}. It also produces light curves and dynamic spectra for sources of interest. 
The Deep Synoptic Array (DSA-110) deployed the Not-So-Fast Radio Burst (NSFRB) search pipeline, an image-plane single pulse search on timescales of 123\,ms -- 160.8\,s \citep{sherman_deep_2026}. It is designed to extend the FRB search pipeline to longer timescales, by performing GPU-accelerated 2D FFT imaging and matched-filter searches over a wide range of burst durations using the \texttt{cerberus} search code. The DSA-110 normally operates in drift-scan mode at a declination of $71.6^{\circ}$, resulting in a field-of-view of $7.1\,\mathrm{deg}^2$ at 1.4\,GHz, of which $0.8\,\mathrm{deg}^2$ is searched for transients \citep{sherman_deep_2026}. \\

Real-time, image-plane transient searches open a valuable new observational window for addressing the challenges of detecting and characterizing known, predicted, and potentially unknown radio transient phenomena. The large data volume associated with the correlation of signals from antenna stations during the imaging process requires averaging of the data, reducing time- and frequency resolution. In a beam-formed search, spatial resolution and/or field-of-view are sacrificed for a higher time- and frequency resolution \citep{vanhaarlem_lofar_2013}. However, a real-time detection of a transient in the image plane retains spatial resolution and field-of-view, and makes it possible to store buffered high-resolution station voltage data for detailed offline analysis. Similar work on FRBs has shown that high time- and frequency data can contain valuable information about the source \citep{snelders_detection_2023}. In addition, low-latency localisation facilitates rapid multi-wavelength follow-up observations. Rapid follow-up is necessary, as radio transients (such as several LPTs) can have activity windows \citep[e.g.,][]{wang_vaster_2026}. Potential additional pulses can provide crucial clues in the characterization of sources, specifically to determine a period or to reveal changing polarisation properties between pulses. Furthermore, a streaming real-time pipeline allows significantly more data to be processed, increasing the chance of detecting rare events. However, the computational cost associated with the necessary calibration make a real-time implementation of an imaging and transient search pipeline challenging, especially at low frequencies. There are a number of instrumental and external effects for which interferometric radio data needs to be calibrated. Instrumental effects that need to be calibrated include bandpass response, complex antenna gains and relative delays induced by electronic components or that are due to differences in cable lengths \citep{vanhaarlem_lofar_2013}. In addition, timestamps made by antenna station clocks can drift, leading to a time-delay between stations. This effect is frequency-dependent \citep{degasperin_systematic_2019}.

Especially calibration for ionospheric effects is computationally expensive. The ionosphere is dynamic and inhomogeneous, with a varying electron density that peaks at an altitude around 300\,km. Low-frequency radio waves received by different antennas have obtained different phase delays, depending on the total electron content (TEC) of the ionosphere along their path. As interferometry is based on measuring phase differences on baselines, only TEC differences can be measured. Varying TEC between antennas impacts radio sources in the image plane in several ways. Large-scale density structures in the ionosphere (associated with the first spatial derivative of the TEC) cause source positions to be shifted from their true position, while smaller-scale density structures (associated with higher order TEC derivatives) can lead to a varying peak amplitude or a distorted source shape \citep{intema_ionospheric_2009, loi_quantifying_2015}. Ionospheric effects can be accounted for by performing direction-independent calibration (if the ionosphere causes an equal phase shift over the field-of-view), or direction-dependent calibration (if the ionosphere is also inhomogeneous within the primary beam of the station). For wide-field radio interferometers, direction-dependent calibration is typically necessary. \\

In this paper, we present \texttt{DIFFLIRT}: Difference LOFAR Imaging for Real-time Transients. \texttt{DIFFLIRT} is capable of performing a real-time search in streaming LOFAR data for transients with a duration on the order of seconds to minutes. By using the dense LOFAR Core and searching for transients in differences between consecutive short-timescale ($1-64$\,s) snapshot images, time-consuming calibration steps can be bypassed. Upon detection of a transient candidate, 20\,min of buffered station voltage data around the transient event is saved for offline processing. It will run on the EuroFlash backend, a new  24/7 commensal search machine for (not-so) fast radio transients. The large LOFAR instantaneous field-of-view ($11.35\,\mathrm{deg}^2$ at 150\,MHz per sub-array pointing; most surveys use two) and the abundant on-sky time (thousands of hours per year) ensure a high discovery potential. In addition, low-latency detection ($\sim$minutes) enables rapid follow-up observations using LOFAR's rapid response mode, while the 5-h buffer of raw station voltages enables precise offline characterization of newly detected sources. \\

In Section~\ref{sec:difflirt_system_description} we describe the system used by \texttt{DIFFLIRT} and the \texttt{DIFFLIRT} pipeline itself. In Section~\ref{sec:results} we present results on computational performance, a sensitivity analysis using simulated transients, re-detections of known transients and the candidate rate. In Section~\ref{sec:discussion} we discuss our results and future plans. We summarise this paper in Section~\ref{sec:conclusion}.

\section{\texttt{DIFFLIRT} system description}
\label{sec:difflirt_system_description}

\subsection{LOFAR and the EuroFlash backend}
\label{subsec:lofar_euroflash}

\texttt{DIFFLIRT} will run commensally in real time, using multi-casting of LOFAR data to the new EuroFlash backend. LOFAR is an array of dipole antenna stations, currently consisting of 52 stations, of which 38 are located in the Netherlands and 14 in other European countries \citep{vanhaarlem_lofar_2013}. Three more International stations are being built (Bulgaria and Italy) or planned (Czech Republic). Twenty-four Dutch stations are grouped closely together and form the Core. The 24 Core stations are each composed of 96 low-band antennas (LBAs; $30 - 80$\,MHz) and two high-band antenna (HBAs; $110 - 240$\,MHz) sub-stations, containing 24 HBA tiles each. Further details, including system equivalent flux densities at different frequencies, can be found in \citet{vanhaarlem_lofar_2013}. The upgrade of LOFAR to LOFAR2.0 will be completed in 2027 \citep{hut_lofar20_2026}. As part of this upgrade, the number of active LBAs in each observation for the Dutch stations will be doubled, increasing the low-band sensitivity. A single clock will be applied to all Dutch LOFAR stations, simplifying ionospheric calibration. Simultaneous LBA and HBA observations will be possible. \texttt{DIFFLIRT} will only use HBA data. Typically, two sub-array pointing's within the HBA tile beam will be observed simultaneously. \texttt{DIFFLIRT} will process these independently. \\

Data streams from all LOFAR stations are multi-casted to the central processing (CEP) facility and the EuroFlash backend. The EuroFlash backend is a new compute cluster dedicated to performing real-time, commensal searches for coherent radio transients on timescales of tens of microseconds to hundreds of seconds. \texttt{DIFFLIRT} focusses on imaging on $\ge1$\,s timescales and targets radio transients on timescales of seconds to minutes, while beam-formed searches for millisecond-timescale transients will also run commensally, in real-time, on the EuroFlash backend. The EuroFlash backend will provide a 5-h buffer of raw station voltages of all Core, Remote and International LOFAR stations. The imaging and transient search performed with \texttt{DIFFLIRT} only uses the Core stations. The large filling-factor of the Core stations makes the transient search sensitive without requiring many pixels in the image. The LOFAR Core has an angular resolution of $111$\,arcsec at $150$\,MHz, assuming natural weighting. As the lack of ionospheric calibration results in a positional offset of on the order of an arcminute as well, candidate transients detected with the LOFAR Core can be localised to a few arcminutes. The buffered raw station data enables detailed offline analysis, providing higher time/frequency resolution (Nyquist-sampled, complex voltage subbands of 195.3125\,kHz each), full polarimetry, and sub-arcsecond localisation. \\

The EuroFlash cluster\footnote{A detailed description of the cluster can be found in \citet{pandey_scalable_2026}.} consists of 14 compute nodes (AMD EPYC turin 9655P). Of these, six nodes contain two Nvidia RTX PRO 6000 Blackwell Server Edition 600W GPUs each. Four GPU-enabled nodes are dedicated to correlating and beam-forming and two for transient search pipelines. The remaining eight CPU-only nodes are used for several transient search pipelines. Up to 5 hours of raw voltage data from all Core, Remote and International LOFAR stations will be stored in a rolling buffer on a pool of solid-state NVMe drives (SSDs) in User Datagram Protocol, i.e., UDP, format. If a trigger is received, the voltage data can be saved for offline analysis. \texttt{DIFFLIRT} will make use of two compute nodes, featuring 96 cores, 768\,GB of RAM and 3.2\,TB of NVMe SSD scratch space each. For \texttt{DIFFLIRT}, the correlator will produce $XX, XY, YX$ and $YY$ visibilities from all Core stations at 1-s time resolution and 3.2\,kHz frequency resolution between $120-168$\,MHz, using the Cobalt3.0 software currently also in use by the LOFAR CEP \citep{broekema_cobalt_2018}. The HBA receiving elements are most sensitive at $120-168$\,MHz, and this part of of the band is least contaminated by RFI \citep{shimwell_lofar_2017}. This results in a data rate of 536$\ \mathrm{MB\ s^{-1}}$. Note that typically, two sub-array pointing's will be observed simultaneously, pointed in different directions within the tile beam. \texttt{DIFFLIRT} will be processing these independently on two CPU-only nodes, effectively doubling the observed sky area. 

\subsection{Making real-time possible: bypass post-correlator calibration}
\label{subsec:no_calibration}

Besides a powerful dedicated backend like EuroFlash, real-time processing is enabled by bypassing costly calibration steps. A static calibration has already been performed when forming the station beams, accounting for cable delays and bad antennas \citep{vanhaarlem_lofar_2013}. The static calibration at station level has improved during the LOFAR2.0 upgrade. Further calibration is usually necessary to account for phase delays caused by the inhomogeneous ionosphere and instrumental effects like drifting clock errors. Phase delays lead to shifted and/or distorted sources in radio images. However, calibration for ionospheric effects and clock drifts is computationally demanding, and impossible to do in real-time with current methods. \\

By using only LOFAR Core stations and taking the difference between consecutive short-timescale snapshots, time-consuming calibration steps after correlation can be bypassed. All Core stations use a synchronised white rabbit-based clock system with a precision of 0.5 ns, preventing phase delays caused by drifting clocks \citep{wang_realtime_2025}. Other instrumental variations (e.g., cable length variations due to temperature changes) do not impact difference images, as they occur on timescales longer than our difference image timescales. 

The LOFAR Core stations are grouped together in a radius of 2\,km. As the station beams are pointed towards the far-field, we can assume the lines-of-sight to be parallel, meaning the distance between the station beams at the pierce point through the ionosphere is on the order of a few km. If the spatial scale of ionospheric inhomogeneities in electron density is larger than the distance between antennas and the TEC gradient is temporally constant within an integration time, the main effect will be shifted source positions, while source shape and amplitude will be negligibly affected \citep{loi_quantifying_2015}. The most prominent ionospheric variations are `travelling ionospheric disturbances' (TIDs) \citep{velthoven_medium_1990, intema_ionospheric_2009}. A range of TID wavelengths has been reported: \citet{loi_quantifying_2015} quotes $100-1000$\,km from \citet{hunsucker_atmospheric_1982}, \citet{intema_ionospheric_2009} reports $250-400$\,km, while \citet{velthoven_medium_1990} divides TIDs into small (tens of km), medium (several hundreds of km) and large ($>1000$\,km) scale. The 2-km radius of the LOFAR Core is decidedly smaller than these ionospheric variations. The spatial inhomogeneity of the ionosphere has also been assessed more directly with LOFAR observations. \citet{mevius_probing_2016} characterise ionospheric phase fluctuations by measuring the diffractive scale, which represents the ionospheric quality of a radio interferometric observation. The diffractive scale is defined as the length scale where the phase variance is 1 rad$^2$. A small diffractive scale implies strong phase variations across the field-of-view and a short coherence time, limiting image quality. \citet{mevius_probing_2016} show that at 150\,MHz, the diffractive scales vary between 3.5 and 30\,km. The longest baseline between LOFAR Core stations is 3.5\,km, suggesting that ionospheric phase variance across the array are typically below 1 rad$^2$ at 150\,MHz. As ionospheric disturbances typically vary on timescales \citep[$10-20$\,min - ][]{velthoven_medium_1990, thompson_interferometry_2017} longer than the integration time ($1-64$\,s), the relative phase delays between consecutive snapshot images are small, so we can assume that ionospheric effects on short-timescale difference images made with the LOFAR Core are negligible. 

Even when small ionospheric shifts and/or distortions remain in the snapshot images, these should be subtracted out in the difference images when they occur on timescales longer than the imaging timescales, as the resolution of the LOFAR Core stations at $120-168$\,MHz ($100 - 150^{\prime\prime}$) is on the same order as the ionospheric offsets. Position offsets are controlled by large-scale density structures, causing angular offsets of $\sim10$\,arcsec for TIDs, up to $\sim1$\,arcmin for more extreme cases like whistler ducts \citep{loi_realtime_2015}. Smaller-scale variations (on the order of a few - tens of km and tens of seconds to minutes) are also observed, but typical associated TEC variations are on the order of 0.1 per cent \citep{intema_ionospheric_2009, loi_quantifying_2015}. Ionospheric electron density differences on these smaller-scales have negligible effects on phase delays for the purposes of this method. However, smaller scale wavefront perturbations can still lead to source shape distortions in radio images \citep{loi_quantifying_2015}. \\

For all observations processed during this project, positions of all detectable sources in uncalibrated short-timescale images have been compared to their catalogue position in the LOw-Frequency ARray Two-metre Sky Survey (LoTSS) \citep{shimwell_lofar_2026}, showing a typical offset on the order of an arcminute. The LoTSS observations used to test this method were mostly taken during Solar minimum (2015$-$2022). As a more active Sun can cause more turbulence in the ionosphere, future observations could be affected by this (though LOFAR2.0 will commence operations as the Sun is returning to quiescence). This offset is constant on short timescales, meaning that persistent radio sources will appear at the same position in consecutive snapshot images. They should thus be subtracted out in the difference images. Small offsets in position could lead to false-positive transient candidates. These are automatically rejected during filtering; see Section~\ref{subsubsec:difflirt_diff_search}. \\

Thus, by using LOFAR Core stations, the computationally expensive calibration after calibration can be bypassed, enabling imaging on seconds timescales in real-time. The same rationale could apply to other dense, low-frequency arrays, such as the Murchison Widefield Array. Facilities that operate at lower frequencies (i.e. < 120 MHz) might suffer from more severe ionospheric effects at lower frequencies. \\

Note that the absence of full calibration implies that the absolute flux density scale of the resulting images is not correct. Flux densities of known persistent sources in the field can be used to estimate the conversion between the uncalibrated flux density and the absolute flux density; see Section~\ref{subsec:sensitivity_recoveryrate}. During re-analysis of buffered data around transient candidates, calibration will be performed, allowing accurate flux density measurement.

\subsection{The \texttt{DIFFLIRT} pipeline}
\label{subsec:difflirt_pipeline}

\begin{figure}
	\includegraphics[width=\columnwidth]{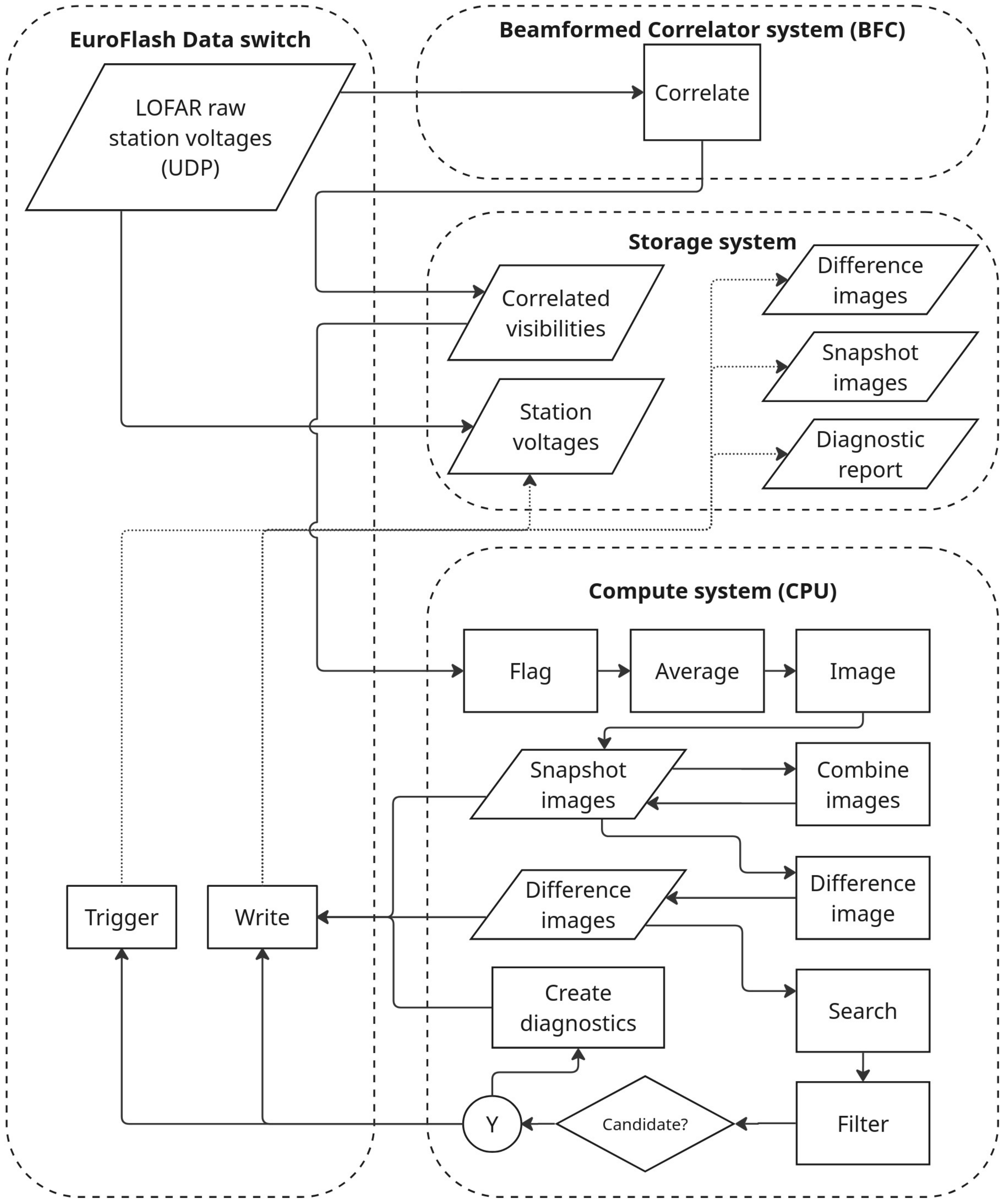}
    \caption{An overview of the EuroFlash and \texttt{DIFFLIRT} data flow, indicated by the solid lines. The \texttt{DIFFLIRT} pipeline is described in detail in Section~\ref{sec:difflirt_system_description}. LOFAR station data is streamed to the correlator and written to the voltage buffer. The input to \texttt{DIFFLIRT} consists of visibilities correlated by the EuroFlash correlator, using the Cobalt3.0 software. If a candidate transient detection with S/N > 7.5 passes filtering, 20 minutes of data around the event are saved (indicated by the dotted lines), along with the snapshot and difference images and a diagnostic report for visual inspection. Typically, this process will run twice in parallel on two compute nodes, processing two sub-array pointing's.}
    \label{fig:pipeline_flowchart}
\end{figure}

\texttt{DIFFLIRT} reads correlated visibilities using the LOFAR Default Pre-Processing Pipeline \citep[\texttt{DP3}\footnote{\url{https://git.astron.nl/RD/DP3}};][]{vandiepen_dppp_2018}. Visibilities are first flagged for RFI with AOFlagger\footnote{\url{https://gitlab.com/aroffringa/aoflagger}} \citep{offringa_morphological_2012}, and then averaged with \texttt{DP3}. An AOFlagger strategy tailored to \texttt{DIFFLIRT} is used to flag RFI. We will use early LOFAR2.0 data to define the final flagging strategy, depending on the current RFI environment. An important difference to the default AOFlagger strategy is that broadband, impulsive signals will not be flagged, as these could be astrophysical transient signals. In addition, the final flagging strategy should include bands that are known to contain (transient) RFI, such as channels between $137-138$\,MHz, which are used for satellite communications. If a lower frequency resolution is sufficient for successful RFI flagging, the correlator will output visibilities at that lower resolution instead of the proposed 3.2\,kHz. After flagging, visibilities are averaged to 97.656\,kHz frequency resolution. The full dataflow related to the \texttt{DIFFLIRT} pipeline within the EuroFlash cluster is shown in Fig.~\ref{fig:pipeline_flowchart}.

\subsubsection{Imaging}
\label{subsubsec:difflirt_imaging}

Stokes I snapshot images are produced using \texttt{WSClean}\footnote{\url{https://gitlab.com/aroffringa/wsclean}} \citep{offringa_wsclean_2014}, which has been integrated into \texttt{DP3}, avoiding an additional write/read step of the visibilities. To allow snapshot imaging, \texttt{DP3} now provides an \texttt{Image} step\footnote{\url{https://dp3.readthedocs.io/en/latest/steps/Image.html}}, which adds imaging capabilities to \texttt{DP3} using the in-memory interface of \texttt{WSClean}. This \texttt{C++} interface exposes the imaging routines of \texttt{WSClean}, along with in-memory structures to provide \texttt{WSClean} with the required (meta)data. The \texttt{Image} step is capable of creating images at a fixed cadence, by aggregating timesteps until the buffer reaches the size that matches the desired cadence. When the buffer is filled, it invokes \texttt{WSClean} through its in-memory interface. Most \texttt{WSClean} features are available through this \texttt{DP3} step, including all deconvolution algorithms that \texttt{WSClean} offers. The main advantage of this imaging step is reduced disk I/O, enabling low-latency imaging applications: it avoids writing the model visibilities to disk in between \texttt{DP3} and \texttt{WSClean}.  The only requirement is that the visibility data (and processing) can fit into memory; a requirement that is easily met for seconds worth of data. Similarly, the in-memory imaging capability could be used in self-calibration pipelines, where one might first calibrate the data using \texttt{DP3}, followed by \texttt{WSClean} to calculate model visibilities, which are used in a following cycle. Ultimately, the goal is to stream the correlator output directly to \texttt{DP3}, bypassing disk I/O entirely. This would mean streaming data straight from the Cobalt correlator to \texttt{DIFFLIRT} on the EuroFlash cluster, so that initial processing stages (flagging, averaging, and potentially early stages of direction independent calibration) could commence without ever writing to disk. \\

Imaging parameters are chosen to minimise compute time while optimising for sensitivity. An overview is provided in Table~\ref{tab:dp3_wsclean_settings}. In real time, it is possible to create snapshot images of $8.6^{\circ}\ \times\ 8.6^{\circ}$ at a 1-s cadence. Snapshot images are also combined to timescales of 8\,s, 16\,s, 32\,s, and 64\,s, by taking the mean of a cube of 1-s snapshot images. In order to maximise the chance that the start and end of the transient line up with the start and end of the snapshot image, additional 8-s, 16-s, 32-s and 64-s images are created where the start time is shifted by half the integration time, creating overlap between snapshot images. Taking the mean of a cube of 1-s images is computationally cheaper than using \texttt{WSClean} to create longer-timescale snapshot images from the visibilities. We determined that the transient sensitivity is the same for both methods by simulating and recovering injected transients. \\

Imaging timescales are chosen to optimise sensitivity to transients with a pulse width of seconds to minutes. In order to provide optimal sensitivity to these transients, the difference images that will be created need an integration time similar to the transient duration. Most currently known LPTs emit on tens of seconds to minutes timescales. A faster imaging cadence opens up a regime of the radio transient phase space that has so far been only sparsely sampled by image-plane transient searches. \\

When creating images from interferometric visibilities, the response of the interferometer (the beam response) can be seen in the image as artefact structures around radio sources, and it depends on the number and orientation of antenna baselines. For LOFAR HBA data from Core stations, these artefact structures look like `spokes' around bright sources (see, e.g., Fig.~\ref{fig:J1634_detection}). As the LOFAR Core is densely populated, it has excellent \textit{uv}-coverage on short timescales, limiting the presence of these structures. However, while Earth rotates, the projection of the sky on the antenna baselines changes, leading to a rotation of these spokes around the persistent sources. If artefact structures have rotated significantly between consecutive snapshot images, they will be misaligned and leave a residual in the difference image. This increases the rms noise level of the image and thus decreases the sensitivity to transient events. In addition, this can introduce false-positive transient candidates. This effect is most prominent in fields that contain bright (tens of Jy) persistent radio sources. In order to limit this effect, the maximum imaging timescale used is 64\,s. An additional reason to limit the maximum difference image timescale is ionospheric variability. As the time separation between snapshot images increases, ionospheric changes become more significant, resulting in less accurate subtraction of consecutive images. As the beam response is relatively stable on short timescales, artefacts caused by the beam response are consistent between consecutive images, and thus removed by the differencing (see, e.g., Fig.~\ref{fig:J1634_detection} and Fig.~\ref{fig:J1101_detection}). Because of this, no CLEAN iterations are performed, as the beam response does not have to be deconvolved from the image to detect transient sources. Due to the lack of calibration, there is no accurate flux scale, meaning that primary beam correction is redundant as well. Additionally, the uniform background noise makes it easier to detect transient sources. Note that beam corrections are currently not supported in the \texttt{DP3} \texttt{Image} step. \\ 

Using LOFAR Core stations at $120-168$\,MHz yields a resolution of about 150\,arcsec. Normally, the main lobe of the synthesised beam is oversampled by a factor $3-5$, corresponding to a scale of $30-50$\,arcsec. We found that transient sources are better recovered by our source finder, the Live Pulse Finder \citep[LPF;][]{ruhe_detecting_2022}, using a scale of 6\,arcsec. The padding is left to the default value of 1.2. A larger value for the padding reduces imaging artefacts at the edges of the image, but increases the compute time per image. The combination of not searching the edges of the image for transients and the differencing between consecutive images mean a larger padding is not necessary. The w-gridder (which is implemented in \texttt{WSClean}) is used to grid each visibility to a small range of w-planes \citep{arras_efficient_2021}. The w-gridder accuracy is lowered from its default value of $10^{-4}$ to $10^{-3}$ for a modest decrease in compute time. This accuracy is sufficient for this method. Baselines between sub-stations in the stations are ignored in the imaging process to suppress sensitivity to large-scale structures in the image, as we expect transients to be point sources, by excluding baselines with a length shorter than 50 wavelengths. During gridding, Briggs weighting is used to weight the visibilities \citep{briggs_high_1995}. The robustness parameter (with values between $2$ and $-2$) selects the level between more natural and more uniform weighting. In natural weighting, visibilities are weighted by the data weights, which are an estimate of their inverse variance. When the visibilities are gridded on the \textit{uv}-plane, their weighted contributions accumulate, meaning densely sampled \textit{uv}-cells contribute more strongly. This maximises sensitivity but leaves higher sidelobe levels. In uniform weighting, visibility’s data weights are the estimate of their inverse variance, but each data weight is divided by the sum of the data weights within its \textit{uv}-cell, giving each occupied cell the same total imaging weight. This suppresses sidelobes at the expense of sensitivity. Reducing sidelobes is important, because residuals of sidelobe structures can appear in difference images, increasing the noise. This effectively reduces the sensitivity to transients. We found that a robustness parameter of 0.6 is a good balance between somewhat suppressing the sidelobes while providing a high sensitivity.

\begin{table}
    \centering
    \caption{\texttt{DP3} and \texttt{WSClean} settings.}
    \label{tab:dp3_wsclean_settings}
    \begin{tabular}{p{1cm}p{4cm}p{2cm}}
    \hline
    \texttt{DP3} \\ \hline
     & numthreads & 96 \\
     & flag.timewindow & 10 \\
     & flag.memoryperc & 25 \\
     & flag.keepstatistics & false \\
     & avg.freqstep & 8 \\
     & image.cadence & 1.001391\,s \\ \hline
    \texttt{WSClean} &  \\ \hline
     & wgridder-accuracy & 1e-3 \\
     & briggs weighting & 0.6 \\
     & niter & 0 \\
     & image size & 5200\,px \\
     & padding & 1.2 \\
     & pol & I \\
     & minuv-l & 50 \\
     & scale & 6" \\
     & no update model required &  \\
    \end{tabular}
\end{table}

\subsubsection{Difference imaging \& transient search}
\label{subsubsec:difflirt_diff_search}

From these snapshot images, difference images are formed at each timescale. Difference images are defined here as the residual from two subtracted consecutive images. Additionally, persistent sources with a constant flux are present in both consecutive snapshot images, and should thus be subtracted out in the difference images. Imaging artefacts are similar in consecutive images and thus should also be subtracted out, meaning difference images are mostly empty. Difference images should only contain residuals from sources with varying flux, or transient sources that suddenly appear. If one looks at difference images that are shorter than the duration of a transient, only the transitions between `on' and `off' will be detected; if a transient remains constant between snapshot images, no transient emission will be detected in the corresponding difference image. Note that instead of taking the difference between images, it is also possible to take the difference of consecutive visibility integrations, and then image the residuals \citep[e.g.,][]{caleb_emissionstateswitching_2024}. We found that this achieves a similar residual image quality, but is computationally more expensive. Taking the difference between images also means snapshot images are available during the visual inspection of candidates, which can help discerning transient candidates from persistent source residuals. \\

The difference images are searched for candidate transient sources using the Live Pulse Finder\footnote{\url{https://github.com/transientskp/lpf}} \citep[LPF;][]{ruhe_detecting_2022}. LPF pinpoints pixel values that exceed a noise model that is created using spatial convolutions. A detection threshold of $5\sigma$ is set for the source finder. The decision for LPF as the source finder is based on computational performance. Only the inner part of the image is searched for transients. For the $8.6^{\circ}\ \times\ 8.6^{\circ}$ images, transients are searched for within a 4$^{\circ}$ radius. As false positives occur more frequently at the edges of the images, these are not searched for transients. Sources outside of the imaged field can have imaging artefacts or aliases that fall within the image. As the prevalence and brightness of imaging artefacts get smaller with distance from the source, this mostly affects the edges of the images. Using the HBA Dual observing mode, with an FWHM of the beam of 3.8$^{\circ}$, the relative sensitivity at 4$^{\circ}$ from the pointing centre is about 5 per cent. 

\subsubsection{Transient candidate filtering}
\label{subsubsec:difflirt_filter}

Several filters are applied to transient candidates. First, candidates are filtered via spatial cross-matching with continuum radio sources. Although continuum radio sources are mostly subtracted out, residuals from imperfect subtraction remain around bright sources. To prevent that such artefacts lead to false positives, candidate transients within a flux-dependent radius of a persistent radio source are rejected. Positions and flux densities of persistent sources are taken from the LoTSS DR3 catalogue \citep{shimwell_lofar_2026}. Initial exclusion radii are determined following the method in \cite{deruiter_transient_2024}. These values were iteratively optimized to achieve a good compromise between mainly minimising the amount of false positives, while not limiting the sky area too much. Using the exclusion radii in Table~\ref{tab:exclusion_radii}, an average of 14 per cent of the field-of-view is sacrificed in this way. \\

Next, candidates that lie on straight lines along the sky are filtered out. These patterns can arise due to positive interference of sidelobe structures around relatively bright persistent sources. As chance alignments of candidates along a straight line on the sky are unlikely to be astrophysical, we filter these by searching for linear structures in the candidate positions using a Hough transform, and remove every line that contains more than five candidates. Isolated candidates and compact clusters are unaffected by this step. \\

\begin{figure}
	\includegraphics[width=\columnwidth]{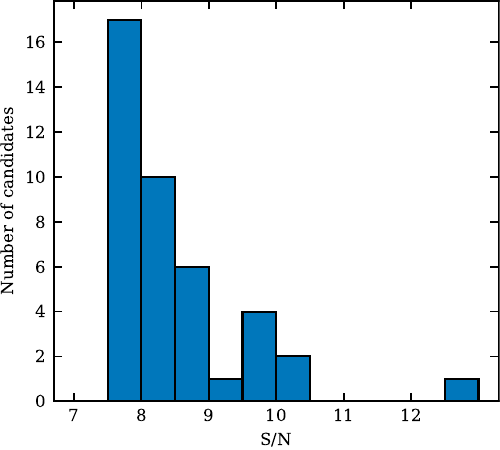}
    \caption{Total number of candidates after filtering within $4^{\circ}$ from the pointing centre of the observation, per S/N bin, for 20 8-h observations imaged at 1-s, 8-s, 16-s, 32-s and 64-s time resolution.}
    \label{fig:snr_hist}
\end{figure}

Candidates at different times and different timescales within 5 arcminutes are grouped together before further filtering. Then, an additional S/N filter is applied, as the detection threshold of $5\sigma$ will still yield many false transient candidates (shown in Fig.~\ref{fig:snr_hist}), due to the large number of trialled pixels (for an 8-h observation, $521 \cdot 10^9$ pixels at a 1-s cadence). Therefore, a conservative secondary detection threshold of $7.5\sigma$ is applied. This threshold is based on a maximum number of false positives per amount of observed time, giving 2 candidates per 8-h observation, while successfully recovering known and injected transients (see Sections~\ref{subsec:known_transients} and \ref{subsec:sensitivity_recoveryrate}). While the secondary detection threshold ensures the number of false positives is limited, the initial detection threshold allows us to look for fainter pulses at the position of a promising candidate, to aid in confirmation of a transient candidate. Furthermore, additional weaker pulses could show patterns that point to RFI; see Section~\ref{subsec:candidate_rate} for a discussion on this. The detection threshold has been determined using archival data. As both the changing noise statistics after the LOFAR2.0 upgrade and the changing RFI environment might impact the false positive rate, this threshold will be further tuned during real-time operations.

\begin{table}
    \centering
    \caption{Exclusion radii for persistent radio sources, per flux bin.}
    \label{tab:exclusion_radii}
    \begin{tabular}{ll}
    \hline
    Catalogue source & Exclusion \\
    flux density & radius \\ \hline
    $>40$\,Jy & 30 arcmin \\
    $8-40$\,Jy & 24 arcmin \\
    $4-8$\,Jy & 22 arcmin \\
    $2-4$\,Jy & 14 arcmin \\
    $1-2$\,Jy & 7 arcmin \\
    $0.5-1$\,Jy & 4 arcmin \\
    $0.1-0.5$\,Jy & 2 arcmin \\ \hline
    \end{tabular}
\end{table}

\subsection{Follow-up}
\label{subsec:follow-up}

\begin{figure}
	\includegraphics[width=\columnwidth]{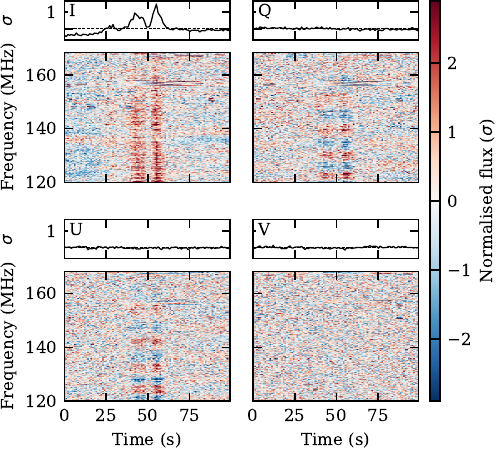}
    \caption{Bandpass-normalised dynamic spectra of Stokes I, Q, U and V of the brightest burst of ILT~J1101+5521, produced with code adapted from \citet{bloot_phenomenology_2024}. In each channel, the median over time was subtracted and the result divided by the channel's robust noise, 1.4826 times the median absolute deviation, so values are in units of the per-channel noise $\sigma$. This removes the bandpass shape and any constant emission from surrounding persistent sources. The median subtraction explains the observed negative emission in the Stokes I dynamic spectrum before the burst. All four panels use the same symmetric colour scale, set to $\pm$ the 99th percentile of the absolute normalised values. Above each dynamic spectrum is the frequency-averaged time series in the same units, on a common y-axis. No channel flagging was applied. The Stokes Q and U panels show the sign alternating with frequency, the signature of Faraday rotation.}
    \label{fig:J1101_detection_dynspec}
\end{figure}

Upon detection of a $7.5\sigma$ candidate, 20\,min of buffered station data around the transient event is saved for offline processing, along with snapshot and difference images. For each candidate, a report with several diagnostics will automatically be created to allow a quick decision on whether the candidate is likely astrophysical in origin and should be analysed in more depth. This candidate report includes a dynamic spectrum, noise levels of the images, number and S/N of candidate transients, their sky positions, elevation and the distances to bright persistent radio sources. The dynamic spectra are produced directly from the visibilities, using code described in \citet{bloot_phenomenology_2024}. An example can be found in Fig.~\ref{fig:J1101_detection_dynspec}. Candidate position will also be cross-matched against known positions of satellites. Satellite cross-matching is not part of automated filtering for two reasons. First, the large amount of satellites could lead to chance alignments of multiple candidates with the same satellite, leading to erroneous candidate removal. Second, we want to track satellites, as satellite detections could provide valuable information on satellite emission properties and for future search and/or filtering methods. Additional features will be added to the diagnostic report in the future based on necessity. Candidates are considered less likely to be astrophysical if they are very narrowband, have a morphology inconsistent with the PSF (e.g., elongated, which is common for residual sidelobe structures), occur in unusually noisy images, cluster in time or position, or lie close to persistent radio sources. \\

Following confirmation, the station data will be reprocessed offline to confirm the detection. Direction-independent calibration will be performed using LINC\footnote{\url{https://git.astron.nl/RD/LINC}}, the same strategy as in the LoTSS survey, described in \cite{shimwell_lofar_2017} and \cite{degasperin_cassiopeia_2020}. Additionally, direction-dependent calibration will be performed using the DDF pipeline\footnote{\url{https://github.com/mhardcastle/ddf-pipeline}} \citep{shimwell_lofar_2019, tasse_lofar_2021}, to get the best-possible flux density and position. Using LOFAR Remote stations instead of only the Core stations increases the transient localisation from on the order of an arcminute to a few arcsecond. International stations contain 96 HBA tiles, resulting in a smaller station beam (FWHM of $2\,\mathrm{deg}$) than Core and Remote stations (FWHM of $3.8\,\mathrm{deg}$) \citep{vanhaarlem_lofar_2013}. When a transient candidate is within the beam of the International stations, those can be included, increasing the transient localisation to sub-arcsecond. This makes multi-wavelength follow-up and cross-matching against several catalogues to search for multi-wavelength counterparts possible, for example: \textit{GAIA} DR3, Pan-STARRS and the \textit{Swift}, eROSITA, \textit{Chandra} X-ray catalogues. \\

Further offline follow-up will follow procedures similar to those developed for archival LOFAR transient searches (LATTES pipeline; Ranguin et al., in preparation). The LORDS software suite\footnote{\url{https://gitlab.com/kmrajwade/lordss}} will be used to estimate the dispersion measure of the transient, and can also be used to create dedispersed radio images. Depending on the extent of the transient in time and frequency, the visibilities can be re-imaged at different time resolutions and in different parts of the band. A polarisation analysis can be performed using RM-Tools\footnote{\url{https://github.com/CIRADA-Tools/RM-Tools}} \citep{vaneck_rmtools_2026}. Using the buffered station voltage data, beam-formed follow-up to achieve microsecond time resolution is also possible.

\section{Results}
\label{sec:results}

LoTSS data was used to develop and test the pipeline. LoTSS Data Release 3 \citep[DR3;][]{shimwell_lofar_2026} covers 88 per cent of the northern sky, divided into 2665 fields separated by 2.58$^{\circ}$, and with spectral coverage between $120-168$\,MHz. LoTSS uses the \texttt{HBA\_DUAL\_INNER} observing mode \citep{vanhaarlem_lofar_2013}. This means all HBA Core sub-stations are used as independent stations and correlated separately, while only the innermost 24 tiles of HBA Remote stations are used, to ensure the same beam shape and field-of-view as Core stations \citep{shimwell_lofar_2017}. First, 28 randomly selected LoTSS fields were used to develop and optimize the pipeline for sensitivity to transients on timescales of seconds to minutes, and for testing computational efficiency. An additional 20 LoTSS fields were used to probe the sensitivity and recovery fraction for this method using injected transient sources (see Appendix~\ref{app:fields}). To ensure statistical homogeneity in terms of computational load and candidate rate, only LoTSS fields with a declination $\delta$ > 20$^{\circ}$ are used, as these are observed in a single continuous 8-h observation. Only observations where all 24 Core stations participated were selected, to ensure a consistent and representative sensitivity. Fields with a Galactic latitude < 5$^{\circ}$ are not used for the injection analysis, as bright extended sources in the Galactic plane reduce difference image quality. An imaging strategy tailored to the Galactic plane and additional or improved filtering could potentially mitigate this problem. This is left for future work. \\

Fields were randomly drawn from the subset of LoTSS fields lying below the 80th percentile in both the number of radio sources with a flux density $> 0.5$\,Jy and the flux density of the brightest persistent source in the field, as these quantities influence the achievable sensitivity. This subset of LoTSS fields is a representative sample of the relatively well-behaved portion of the sky, while still covering the majority of the Northern Hemisphere. LoTSS visibilities are available at a time resolution of 1\,s and a frequency resolution of 12.1875\,kHz on the LOFAR Long-Term Archive\footnote{\url{https://lta.lofar.eu/}} \citep[LTA;][]{renting_lofar_2012}. In addition, fields containing known transient sources were processed as validation of the pipeline.

\subsection{EuroFlash benchmark}
\label{subsec:euroflash_benchmark}

To perform a transient search in real-time, \texttt{DIFFLIRT} should be capable of reading, flagging, averaging, imaging, and searching for transients in less than the observation duration. As the pipeline runs in real-time, the latency between a transient event and a detection is almost completely due to the accumulation of data. The latency incurred by the correlation is on the order of seconds. In order to test the processing time of the full pipeline, we have used 10-minute chunks of data from several LoTSS observations. The input to the pipeline consists of 232 measurement sets. Each measurement set corresponds to one 195.3125-kHz subband, with 16 frequency channels per subband. The time resolution is 1.001391\,s, leading to a total of 599 timesteps. Each measurement set contains 1128 baselines between 48 sub-stations, from the 24 Core stations. Visibilities are recorded for 4 coherence products: XX*, YY*, Re(XY), and Im(XY). Each measurement set is $\sim$500\,MB. The main tunable parameters that influence the processing time are the imaging cadence and the image size. At a 1-s imaging cadence, we can image $75\,\mathrm{deg}^2$ in real-time, from which the central $50\,\mathrm{deg}^2$ are searched for transients. A 1-s imaging cadence opens up a regime of the radio transient phase space that has so far been only sparsely sampled by image-plane transient searches. It is possible to image a higher cadence at the cost of field-of-view. However, across the LOFAR HBA band, a dispersion measure of $7\ \mathrm{pc\ cm^{-3}}$ introduces a dispersive time delay of 1\,s. A higher imaging cadence would thus only provide additional sensitivity for short timescale transients with a low dispersion measure. A 1-s imaging cadence allows us to search for transients out to the 5 per cent power point of the LOFAR station beam. This large field-of-view provides sensitivity in the centre of the image, while offering substantial discovery potential for rare, bright transients further from the pointing centre, where the sensitivity is lower due to the primary beam (see also Section~\ref{subsec:sensitivity_recoveryrate}). Table~\ref{tab:compute_time} shows the relative contributions of several steps in the pipeline for several observing configurations.

\begin{table}
    \centering
    \caption{Contributions of different steps in the pipeline for several observing configurations. These configurations are tested on 10-min data chunks.}
    \label{tab:compute_time}
    \begin{tabular}{lcccr}
        \hline
        \textbf{EuroFlash} & \shortstack{Read, flag\\\& average} & Image & \shortstack{Transient\\search} & Total \\
        $50\,\mathrm{deg}^2$, 8\,s & 183\,s & 32\,s & 50\,s & 265\,s \\
        $12.5\,\mathrm{deg}^2$, 1\,s & 177\,s & 62\,s & 51\,s & 290\,s \\
        $50\,\mathrm{deg}^2$, 1\,s & 183\,s & 192\,s & 227\,s & 602\,s \\
        \hline
    \end{tabular}
\end{table}

\subsection{Sensitivity \& recovery fraction}
\label{subsec:sensitivity_recoveryrate}

To probe the sensitivity and recovery fraction of this method, simulated transients are injected in the visibilities of 20 LoTSS observations (see Table~\ref{app:fields}). Using \texttt{DP3}'s makesourcedb and predict \citep{vandiepen_dppp_2018}, a sky model for a transient of a given flux density and duration and at a given location is made and added to the visibilities of an existing observation, assuming a flat spectrum. We inject transients with a constant time profile (`tophat') and durations between $1-60$\,s, in steps of 1\,s. For each duration, we inject 10 transients at a random location in the field, leading to a total of 12,000 injections. \\

\begin{figure}
	\includegraphics[width=\columnwidth]{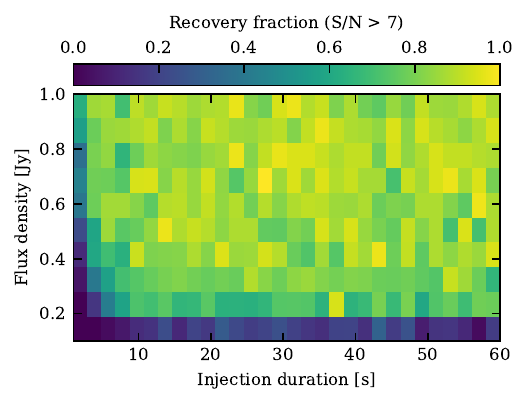}
    \caption{The recovery fraction (percentage of injected transients detected above the threshold) versus the the flux density and duration of the injected transients, for injections within 1.5$^{\circ}$ from the centre of the field and a lowest imaging time resolution of 8\,s.}
    \label{fig:recoveryrate_flux_time_tophat}
\end{figure}

In this section, results from different injection configurations are shown. The first configuration matches the sky-model subtraction work in \citet{deruiter_transient_2024}. Transients are injected within a 1.5$^\circ$ radius of the centre of the field. The injections have a flux density from 0.1\,Jy to 1\,Jy, matching the low to medium end of flux densities of known LPTs. In the second and third configuration, transients are injected within a 4.6$^\circ$ radius of the centre of the field (the first null of the LOFAR HBA beam). The second configuration consists of injected transients with a flux density between 0.1 and 0.5\,Jy, which matches the flux densities in Stokes~I of LPTs detected with LOFAR. The third configuration consists of injected transient with a flux density between 0.5 and 10\,Jy, which matches the flux densities of brighter LPTs. These configurations are used to determine up until what angular distance from the centre of the field the method is sensitive to weaker and brighter transients. In all cases, the shortest timescale on which images were made was 8\,s, as at the time of the analysis, we did not yet know a real-time implementation of this pipeline at 1-s cadence was feasible. Fig.~\ref{fig:recoveryrate_flux_time_tophat} shows that this lowers the recovery fraction of transients with a duration shorter than 8\,s. \\

\begin{figure}
	\includegraphics[width=\columnwidth]{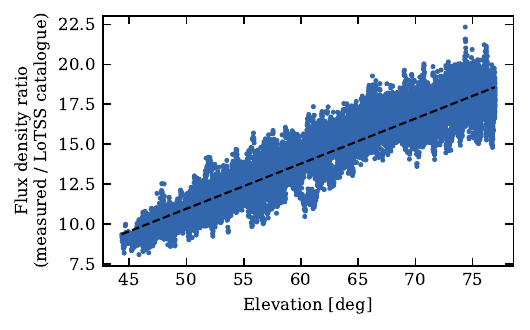}
    \caption{Flux density ratio versus elevation. The blue points correspond to individual flux density measurements; the black dashed line represents a linear fit. The flux density ratio here is the ratio between the measured flux density in the uncalibrated difference images and the flux density as listed in the LoTSS source catalogue. The measured flux density is already corrected for the primary beam. }
    \label{fig:beamcorrect}
\end{figure}

The absence of full calibration implies that the absolute flux density scale of the resulting images is incorrect. To convert between the uncalibrated flux scale and the real flux, we use the mean of the ratio between the flux measured in the uncalibrated images and the catalogue flux value, for all persistent radio sources in the LoTSS catalogue above 1\,Jy, as shown in Fig.~\ref{fig:beamcorrect}. This ratio strongly depends on elevation due to the sensitivity pattern of the combination of the element and station beam. At lower elevation, the antennas are less sensitive, leading to a lower measured flux when not calibrated for, and thus a lower ratio. The spread around the linear relation with elevation is caused by multiple factors, such as the intrinsic flux density of the LoTSS survey of 6 per cent \citep{shimwell_lofar_2026}, ionospheric variability and background noise fluctuations. In addition to this time-dependent scaling, a position-dependent scaling is used to account for the sensitivity of the synthesized beam. Depending on the angular separation of the injected transient and the pointing centre of the observation, the flux of the injection is scaled by a factor $\exp(\frac{d^2}{2\sigma^2})$. Here, $d$ is the angular separation between the injected transient and the pointing centre of the observation and $\sigma$ is the standard deviation of the station beam. Here, $\sigma = \frac{FWHM}{2\sqrt{2 \ln{2}}}$ with $FWHM = 3.80^{\circ}$ for the \texttt{HBA\_DUAL\_INNER} observing mode \citep{vanhaarlem_lofar_2013}. Injections that are randomly placed at the location of a persistent source will be automatically rejected. We ignored these injections in the statistics presented here. In the fields used for injections, on average 14 per cent of the field is excluded from the transient search. \\

\begin{figure}
	\includegraphics[width=\columnwidth]{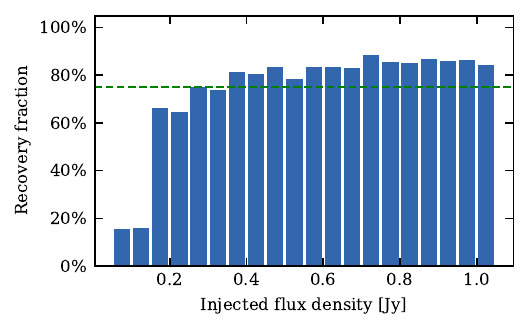}
    \caption{The recovery fraction (percentage of injected transients detected above the threshold) versus the flux density of the injected transients, for injections within 1.5$^{\circ}$ from the centre of the field and a lowest imaging time resolution of 8\,s. The horizontal green dashed line corresponds to 75 per cent completeness. The flux densities in this configuration match the low to medium end of flux densities of known LPTs.}
    \label{fig:flux_vs_recfrac_tophat}
\end{figure}

Fig.~\ref{fig:flux_vs_recfrac_tophat} shows that for injections within 1.5$^{\circ}$ from the centre of the field, roughly 75 per cent of injections with a flux density of 250\,mJy or higher are detected above the threshold. Transients with a lower flux density do not stand out above the noise enough to be robustly detected. The recovery fraction also depends on the duration of the injected transient, as can be seen in Fig.~\ref{fig:recoveryrate_flux_time_tophat}. Transients appear fainter if their duration is shorter than the shortest imaging timescale. For this analysis, the time profile of the transient was held constant. A smoother rise of a transient (even on the same timescale) would lead to a slightly decreased S/N, depending on the binning of the images compared to the transient event \citep[see also][]{carbone_calculating_2017}. Note that even for transients with a constant time profile, the binning of images is important. A transient that starts exactly at the start of a snapshot image will have a flux density in the difference image that is twice as high as a transient that starts halfway in a snapshot image. Another factor affecting the recovery fraction is the presence of bright persistent sources in or near the field. Of the 20 fields used in the simulations presented here, P309+30 has the lowest recovery rate. This is due to the fact that this field is only 12.65$^{\circ}$ away from Cygnus~A, the brightest source in the radio sky at this frequency, with a flux density of $10.7$\,kJy \citep{degasperin_cassiopeia_2020}. The artefact structures around Cygnus~A extend into P309+30, increasing the noise and thus lowering the recovery rate for injected transients. In summary, the three reasons that injected transients with a flux density above 250\,mJy are missed (which is the case for 25 per cent of injected transients), are a duration significantly shorter that the imaging timescale, increased noise levels at the location of the injection due to artefact structures of bright persistent sources and/or the relative binning of snapshot images compared to the start of a transient.

\begin{figure}
	\includegraphics[width=\columnwidth]{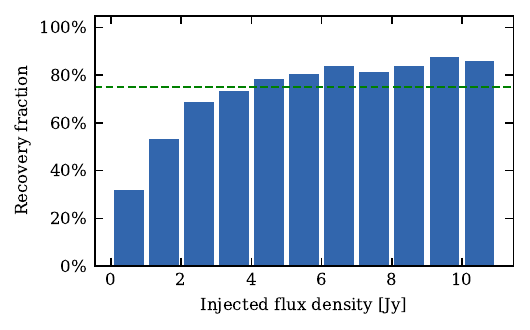}
    \caption{The recovery fraction (percentage of injected transients detected above the threshold) versus the flux density of the injected transients, for injections within 4.6$^{\circ}$ from the centre of the field (the first null of the LOFAR HBA beam) and a lowest imaging time resolution of 8\,s. The horizontal green dashed line corresponds to 75 per cent completeness. The flux densities in this configuration match the flux densities in Stokes I of brighter LPTs.}
    \label{fig:flux_vs_recfrac_tophat_5800_bright}
\end{figure}

\begin{figure*}
	\includegraphics[width=\columnwidth]{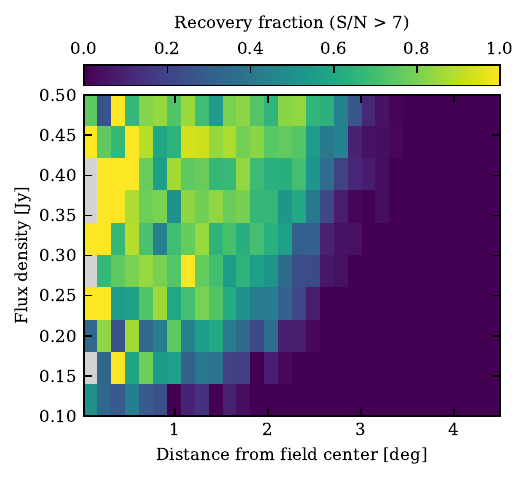}
    \includegraphics[width=\columnwidth]{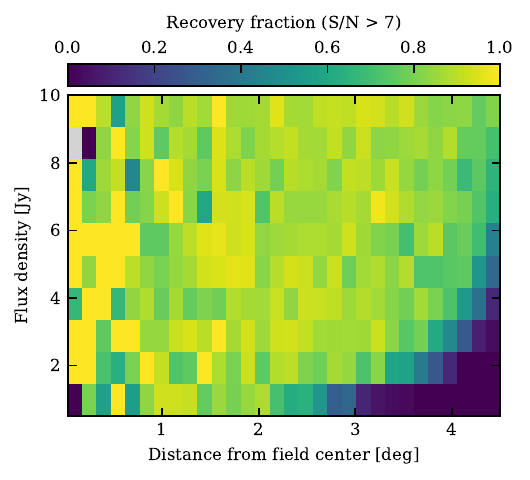}
    \caption{The recovery fraction (percentage of injected transients detected above the threshold) versus the flux density and distance from the field centre of the injected transients, for injections within 4.6$^{\circ}$ (the first null of the LOFAR HBA beam) and a lowest imaging time resolution of 8\,s. The recovery fraction is lower further from the centre of the field due to the lower primary beam sensitivity. Left: The flux densities in this configuration match the flux densities in Stokes I of LPTs detected with LOFAR. Right: The flux densities in this configuration match the flux densities in Stokes I of brighter LPTs.}
    \label{fig:recoveryrate_flux_distance_tophat_5800}
\end{figure*}

Fig.~\ref{fig:flux_vs_recfrac_tophat_5800_bright} and \ref{fig:recoveryrate_flux_distance_tophat_5800} show that for injections within 4.6$^{\circ}$ from the centre of the field, roughly 75 per cent of injections with a flux density of 4\,Jy or higher are detected above the threshold. For injections with a flux density that is comparable to the currently known LPTs detected with LOFAR, the recovery fraction at these large angular separations from the centre of the field is limited.

\begin{figure}
	\includegraphics[width=\columnwidth]{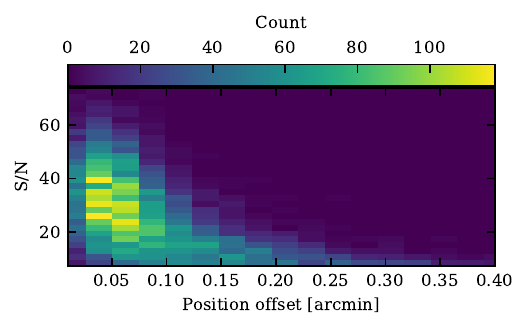}
    \caption{The offset between the injected and recovered position for all injected transients. Artefact structures or noise fluctuations imposed on the transient position might cause the brightest pixel associated with an injected transient to appear at a position different from the injected position. The S/N ratio of such a recovered injection will be lower.}
    \label{fig:inj_snr_posdiff_tophat}
\end{figure}

\subsection{Candidate rate}
\label{subsec:candidate_rate}

The pipeline presented here will run commensally whenever LOFAR is observing, and buffer 20\,minutes of station data around candidate transients. Buffered candidate transient data is stored on the same storage node as the raw UDP station data buffer. To avoid excessive demands on the buffer capacity, it is essential that the number of transient candidates passing the automated filtering remains limited. The candidate rate should be sufficiently low to allow for visual inspection. \\

\begin{figure}
	\includegraphics[width=\columnwidth]{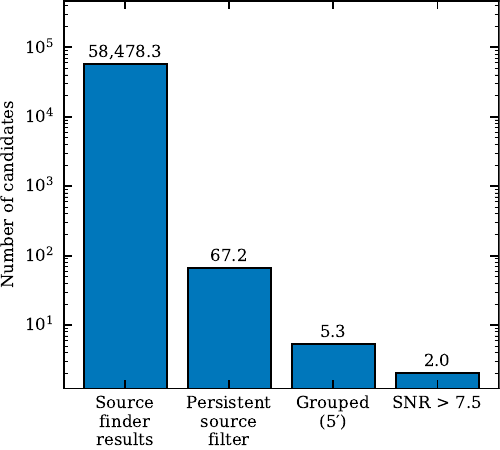}
    \caption{Average number of candidates within $4^{\circ}$ from the pointing centre of the observation, per filtering step, for an 8-h observation imaged at 1-s, 8-s, 16-s, 32-s and 64-s time resolution. }
    \label{fig:candidaterate_steps}
\end{figure}

Most candidate transients before filtering are located around persistent radio sources. Due to the lack of calibration, phase delays induced by the ionosphere can cause persistent sources to appear at a different position on the sky between images, meaning residuals from persistent sources remain after differencing. By excluding a small area around brighter persistent sources (see Table~\ref{tab:exclusion_radii}), these candidate transients are filtered out. Fig.~\ref{fig:candidaterate_steps} shows the amount of candidates per filtering step. After all candidate filtering steps, an 8-h observation typically produces 2 candidates above the S/N threshold of 7.5. \\

\begin{figure}
	\includegraphics[width=\columnwidth]{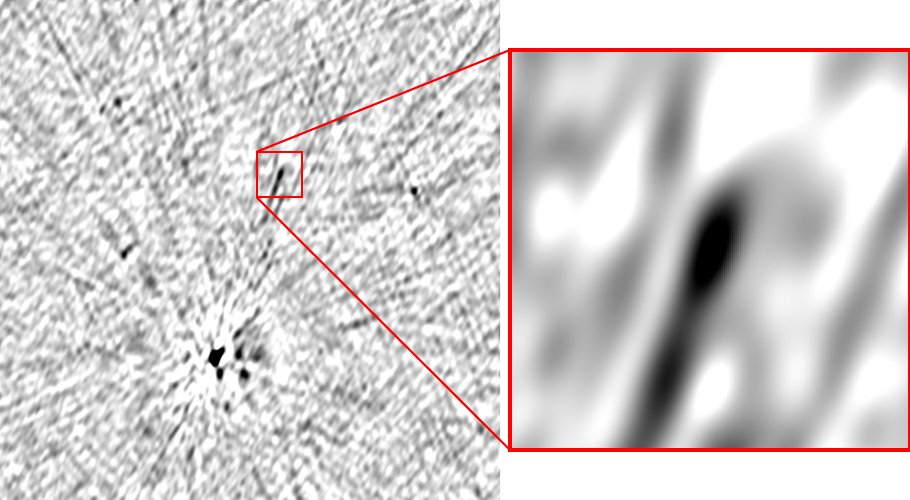}
    \caption{A false positive transient candidate in a 16-s difference image of P152+22. The clearly elongated shape makes it easy to identify as a false positive during visual inspection.}
    \label{fig:falsepositive_radial_artefact}
\end{figure}

False positives can be categorised into several groups. Remaining residuals of sidelobe structures after subtraction can cause significant amounts of false positives. Most of these are filtered out by excluding regions around catalogued persistent sources. The exclusion radius is set as a function of the persistent source flux density, which captures the typical extent of the associated sidelobes. In some cases sidelobe structures extend beyond these exclusion radii, resulting in candidate transients that make it past filtering. An example of this can be seen in Fig.~\ref{fig:falsepositive_radial_artefact}. This could be prevented by enlarging the exclusion radii, but this would come at the cost of searching less sky for transients. Candidates arising from sidelobe structures extending beyond the exclusion radii are almost never bright enough to peak above the S/N threshold. However, when there are multiple bright persistent sources in or near the field, their sidelobe structures can enhance each other, which can lead to false positive candidates that make it past the S/N threshold. Candidate transients caused by sidelobe structures can be classified relatively easily, as a nearby persistent (bright) source is easily recognisable. In addition, candidate transients in this category usually do not have the shape of the PSF (which is expected for transient point sources), but rather a more elongated shape. Future work to automatically filter on shape would therefore be valuable. \\

False positives can also be caused by RFI. Different types of RFI have varying impact on short timescale images. Air traffic control, amateur radio, emergency pagers, satellite transmissions and digital audio broadcasting are all strong sources of RFI at LOFAR HBA frequencies ($110-188$\,MHz) \citep{offringa_lofar_2013}. The main source of RFI that is challenging for this project is unintended electromagnetic radiation (UEMR) from satellites. At LOFAR HBA frequencies, Starlink satellites can emit broadband signals up to a few Jy, and narrowband signals of 10 to $\sim$500\,Jy \citep{divruno_unintended_2023}. When in the main beam of the telescope, these sources outshine astrophysical sources. Even sidelobe detections can impact observations. Narrowband, transient RFI in the $137-138$\,MHz range, which is used for satellite communications, can result in bright candidate transients that have the shape of the synthesised beam, therefore passing visual inspection (Ranguin et al., in preparation). The new generation of Starlink satellites is confirmed to also emit bright UEMR \citep{bassa_bright_2024}. Using \texttt{DIFFLIRT} to search for transients in archival LoTSS observations, we regularly detect satellite emissions, at different frequencies and with different time and frequency structures. 

\subsection{Detected known transients}
\label{subsec:known_transients}

Three known transients are used to test the pipeline: both LPTs that have been previously detected by LOFAR: ILT~J1101+5521 \citep{deruiter_white_2025} and ILT~J1634+44 \citep{bloot_strongly_2025, dong_chime_2025}, and a 41-s pulsar with broad pulses \citep[PSR J0311+1402, ][]{wang_discovery_2025}.

\subsubsection{ILT~J1101+5521}
\label{subsec:J1101}

ILT~J1101+5521 was discovered in a commensal transient search \citep{deruiter_white_2025} of the first LoTSS data release \citep{shimwell_lofar_2019}, by searching for transient Stokes~I emission in sky-model subtracted, 8-s snapshot images. In total, 7 pulses were detected in five observations, with peak flux densities between $46 \pm 14$ and $256 \pm 10$\,mJy. Four follow-up observations yielded no additional detections. An overview of all detected pulses can be found in Table~\ref{tab:J1101}. The roughly minute-long pulses have an underlying periodicity of 125.5\,min. Optical follow-up confirmed ILT~J1101+5521 is an M dwarf -- white dwarf binary, where the orbital period matches the period of the radio pulses. The pulses show a dispersion measure of $16 \pm 6$\,pc~cm$^{-3}$\\

\begin{figure*}
	\includegraphics[width=\columnwidth]{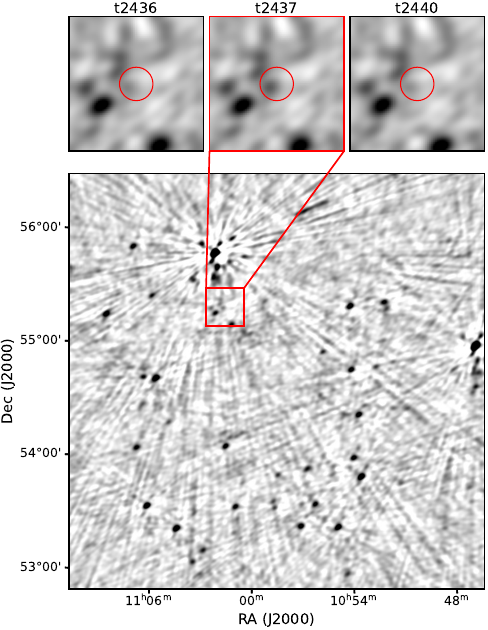}
    \includegraphics[width=\columnwidth]{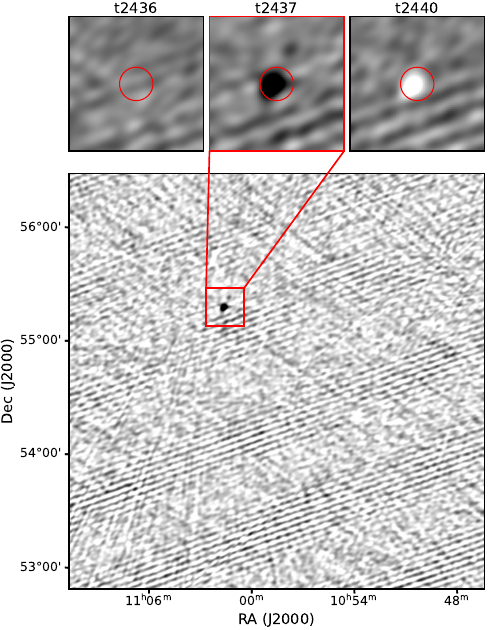}
    \caption{The bottom panels show 8-s snapshot (left) and difference (right) images of P164+55 during an ILT~J1101+5521 event. The top panel shows three zoomed-in 8-s snapshot (left) and difference (right) images, before, during and after a burst from ILT~J1101+5521. The location of ILT~J1101+5521 is indicated by a red circle. At timestep t2437, ILT~J1101+5521 is detected in the difference image with a S/N of 16.1.}
    \label{fig:J1101_detection}
\end{figure*}

Using \texttt{DIFFLIRT}, the three brightest of those pulses are detected above the S/N threshold. These pulses have peak flux densities in Stokes~I of $256 \pm 10$\,mJy (S/N 16.1), $123 \pm 7$\,mJy (S/N 13.5), and $93 \pm 8$\,mJy (S/N 8.1). Table~\ref{tab:J1101} shows an overview of the different detected pulses in each observation. The difference and snapshot images in which the brightest pulse is detected can be seen in Fig.~\ref{fig:J1101_detection}. As the pointing centre of the LoTSS observations in this direction is 0.82$^{\circ}$ from the location of the transient, the primary beam sensitivity is 88 per cent. The method used for the original detection of ILT~J1101+5521 only searches for transient within 1.5$^{\circ}$ of the pointing centre of the observation \citep{deruiter_transient_2024}. With uncalibrated difference imaging, a larger field-of-view can be searched for transients, meaning observations with a pointing centre with a larger separation from the transient location can be searched for additional pulses. Analysis of the two next-closest LoTSS observations (P165+57 and P169+55, with primary beam sensitivities of 52 and 40 per cent) yields no additional pulses, however. The three 8-h observations containing the pulses detected with \texttt{DIFFLIRT} yield 27 candidate transients with a S/N above the threshold. Of these, 21 are true positives, at different timescales and timesteps. 

\begin{table}
    \centering
    \caption{All Stokes I peak flux densities of pulses from ILT~J1101+5521. The \texttt{DIFFLIRT} S/N is the maximum S/N for each pulse. The burst is detected at multiple timesteps and timescales. All observations are at the same pointing, at an angular separation from the phase centre of 0.82$^{\circ}$, with a primary beam sensitivity of 88 per cent.}
    \label{tab:J1101}
    \begin{tabular}{llll}
    Pointing & Observation ID & $S_I$ [mJy] & \texttt{DIFFLIRT} S/N \\ \hline
    P164+55 & L801324 & $256 \pm 10$ & 16.10 \\ 
     &  & $78 \pm 11$ & - \\ \hline
    P164+55 & L801380 & $123 \pm 7$ & 13.47 \\
     &  & $41 \pm 6$ & - \\ \hline
    P164+55 & L801366 & $93 \pm 8$ & 8.14 \\ \hline
    P164+55 & L259781 & $68 \pm 12$ & - \\ \hline
    P164+55 & L801338 & $46 \pm 14$ & - \\ \hline
    \end{tabular}
\end{table}

\subsubsection{ILT~J1634+44}
\label{subsec:J1634}

ILT~J1634+44 was independently co-discovered both in an untargeted search for circularly polarised pulses \citep{bloot_strongly_2025} in the first LoTSS data release \citep{shimwell_lofar_2019}, and in the CHIME/FRB single pulse pulsar survey \citep{dong_chime_2025}. With LOFAR, there have been detections of 19 pulses, 18 of which have (also) been detected in Stokes~I, with peak flux densities between $51 \pm 4$ and $383 \pm 52$\,mJy. No pulses are detected in the observation with the pointing centre closest the transient location. An overview of all pulses detected in Stokes~I can be found in Table~\ref{tab:J1634}. ILT~J1634+44 has pulses with 100 per cent circular polarisation as well as pulses with 100 per cent linear polarisation. UV and optical survey data suggest a white dwarf with most likely an ultracool dwarf or another white dwarf as a companion. The pulses show a dispersion measure of $22.5 \pm 5.5$\,pc~cm$^{-3}$. \\

\begin{figure*}
	\includegraphics[width=\columnwidth]{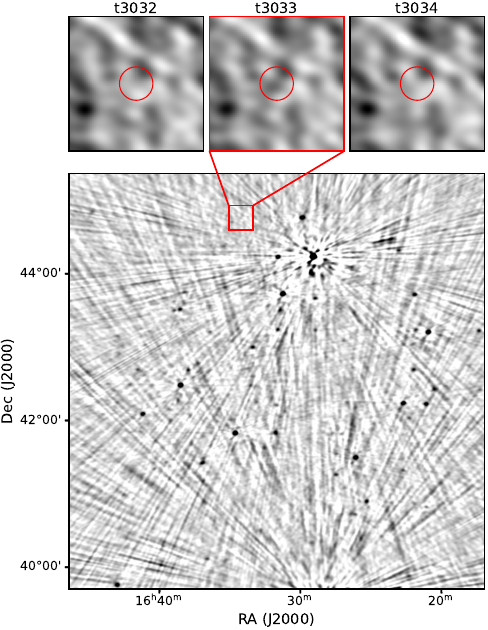}
    \includegraphics[width=\columnwidth]{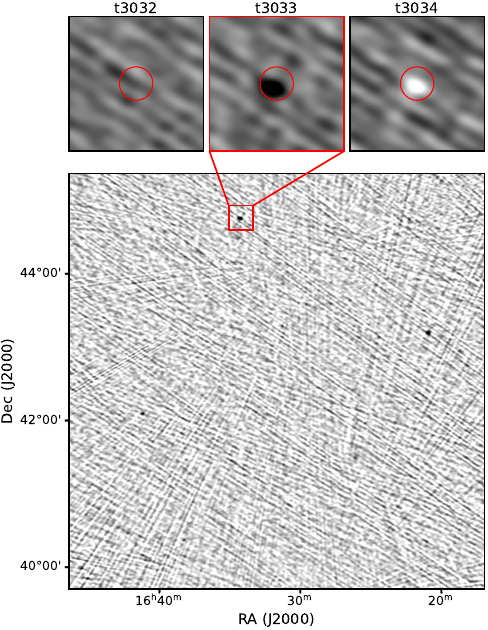}
    \caption{The bottom panels show 8-s snapshot (left) and difference (right) images of P247+43 during an ILT~J1634+44 event. The top panel shows three zoomed-in 8-s snapshot (left) and difference (right) images, before, during and after a burst from ILT~J1634+44. The location of ILT~J1634+44 is indicated by a red circle. At timestep t3033, ILT~J1634+44 is detected in the difference image with a S/N of 11.5.}
    \label{fig:J1634_detection}
\end{figure*}

Using \texttt{DIFFLIRT}, three pulses are detected above the S/N threshold, with peak flux densities in Stokes~I of $283 \pm 6$\,mJy (S/N 8.9), $229 \pm 8$\,mJy (S/N 11.5) and $152 \pm 5$\,mJy (S/N 10.6). Table~\ref{tab:J1634} shows an overview of the different detected pulses in each observation. The difference and snapshot images in which the brightest pulse is detected can be seen in Fig.~\ref{fig:J1634_detection}. For the two brighter pulses, the pointing centre of the observation is 2.29$^{\circ}$ from the location of the transient, where the primary beam sensitivity is reduced to 36.4 per cent. The last pulse is at an angular distance of 1.85$^{\circ}$, with primary beam sensitivity of 51.95 per cent. The other pulses are not detected because of either a lower brightness or because the larger offset between the  pointing centre and the transient location results in a lowered primary beam sensitivity.

\begin{table}
    \centering
    \caption{All Stokes I peak flux densities of pulses from ILT~J1634+44, along with the angular separation between the transient location and the pointing centre and the primary beam sensitivity at that separation (assuming a Gaussian beam shape).}
    \label{tab:J1634}
    \begin{tabular}{lllll}
    Pointing & Ang. sep. & PB sens. & $S_I$ [mJy] & \texttt{DIFFLIRT} S/N \\ \hline
    P251+45 & 1.85$^{\circ}$ & 52.0\% & $152 \pm 52$ & 10.59 \\
     &  &  & $131 \pm 6$ & - \\
     &  &  & $91 \pm 6$ & - \\
     &  &  & $51 \pm 4$ & - \\ \hline
    P247+43 & 2.29$^{\circ}$ & 36.4\% & $283 \pm 6$ & 8.93 \\
     &  &  & $229 \pm 8$ & 11.52 \\
     &  &  & $102 \pm 5$ & - \\
     &  &  & $100 \pm 7$ & - \\
     &  &  & $41 \pm 7$ & - \\ \hline
    P248+48 & 2.79$^{\circ}$ & 22.4\% & $120 \pm 25$ & - \\ \hline
    P251+43 & 3.00$^{\circ}$ & 17.7\% & $302 \pm 17$ & - \\
     &  &  & $184 \pm 18$ & - \\
     &  &  & $163 \pm 18$ & - \\
     &  &  & $142 \pm 23$ & - \\
     &  &  & $129 \pm 14$ - \\ \hline
    P243+45 & 3.38$^{\circ}$ & 11.2\% & $382 \pm 52$ & - \\
     &  &  & $179 \pm 36$ & - \\
     &  &  & $151 \pm 33$ & - 
    \end{tabular}
\end{table}

\begin{figure}
	\includegraphics[width=\columnwidth]{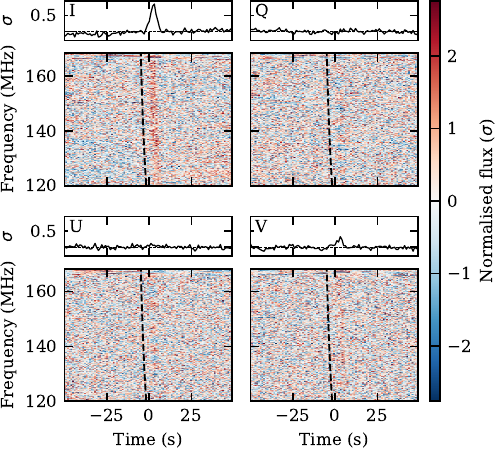}
    \caption{Bandpass-normalised dynamic spectra of Stokes I, Q, U and V of the brightest burst of ILT~J1634+44, produced with the same method as described in Fig.~\ref{fig:J1101_detection_dynspec}. The dashed line shows the dispersive sweep from the DM of $22.5 \pm 5.5$\,pc~cm$^{-3}$, offset from the burst as to not cover it.}
    \label{fig:J1634_detection_dynspec}
\end{figure}

\subsubsection{PSR~J0311+1402}
\label{subsec:J0311}

PSR~J0311+1402 is a pulsar with a 41-s period, initially discovered by ASKAP \citep{wang_discovery_2025}, and subsequently detected in follow-up observations by Parkes, MeerKAT and the Green Bank Telescope. \citet{wang_discovery_2025} report a DM of $21\pm3$\,pc\,cm$^{-3}$ from ASKAP observations and $19.9\pm1.4$\,pc\,cm$^{-3}$ from MeerKAT observations. PSR~J0311+1402 has been detected by the Large Phased Array of the Pushchino Radio Astronomy Observatory at 111\,MHz, reporting a DM of $1\pm0.5$\,pc\,cm$^{-3}$ \citep{tyulbashev_pushchino_2025}. Kuiper et al. (in preparation) detected PSR~J0311+1402 in an untargeted reprocessing of the LOFAR Tied-Array All-Sky Survey \citep[LOTAAS;][]{sanidas_lofar_2019,tan_lofar_2018}, after which it was also detected in LoTSS imaging observations. The DM was found to be $1.402\pm0.004$\,pc\,cm$^{-3}$, which with the NE2025 electron-density model \citep{ocker_ne2025_2026} places the pulsar at about 124\,pc, making it likely the nearest known radio pulsar. The integrated profile has a full width at half maximum of $451\pm26$\,ms. \\

The combination of wide pulses, a low DM and a long period make this pulsar difficult to detect for beam-formed pulsar searches. In beam-formed pulsar searches, the dispersive sweep of a signal is used as a filtering mechanism. In searches that remove the zero-DM signal or skip the lowest DMs to suppress interference, this pulsar would not be detected. The dispersive sweep across the LOTAAS band (119--151\,MHz) is 0.15\,s, only a third of the 0.45\,s pulse. In addition, the long period means that there are relatively little rotations, while red noise reduces the sensitivity of Fourier searches further (Kuiper et al., in preparation). Fast imaging searches such as \texttt{DIFFLIRT} do not suffer from this. As no de-dispersion is performed, the relevant pulse width is the intrinsic pulse width plus the dispersive delay. Difference image searches are most sensitive to pulses whose width is comparable to, but slightly shorter than, the imaging cadence, so that each pulse is confined to a single image rather than split across consecutive ones. Otherwise, both consecutive images contain emission from the pulse, meaning the difference in flux density between timesteps is lower. For periodic sources, sensitivity is likewise highest when the period exceeds the imaging cadence, so that successive pulses fall in separate images. This differs from searches in snapshot images, where multiple pulses per image increase the integrated flux and improve detectability. \texttt{DIFFLIRT} is therefore especially well suited for pulsars with relatively wide pulses (on the order of hundreds of ms) and long periods, such as PSR~J0311+1402. \\

Using \texttt{DIFFLIRT}, two LoTSS observations of the pointing covering the location of the pulsar (P048+14) have been processed. The angular separation from the phase centre of the pointing to the pulsar location is 0.84$^{\circ}$, corresponding with a primary beam sensitivity of 87 per cent. In the first observation (observation ID L632231, spanning 8 hours), PSR~J0311+1402 was detected in 160 1-s images above the S/N threshold of 7.5, with a maximum S/N of 20.1, meaning that 23 per cent of the rotations are detected. In the second observation (observation ID L2030409, spanning 2 hours), PSR~J0311+1402 was detected in 18 1-s images above the S/N threshold of 7.5, with a maximum S/N of 12.1, meaning that 10 per cent of the rotations are detected. 

\begin{figure}
	\includegraphics[width=\columnwidth]{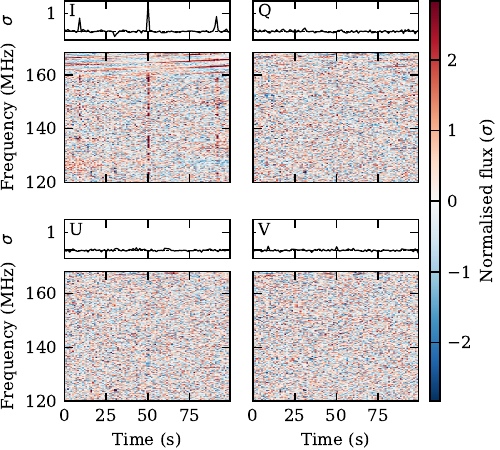}
    \caption{Bandpass-normalised dynamic spectra of Stokes I, Q, U and V of the brightest burst of PSR~J0311+1402, produced with the same method as described in Fig.~\ref{fig:J1101_detection_dynspec}}
    \label{fig:J0311_detection_dynspec}
\end{figure}

\begin{figure*}
    \includegraphics[width=\columnwidth]{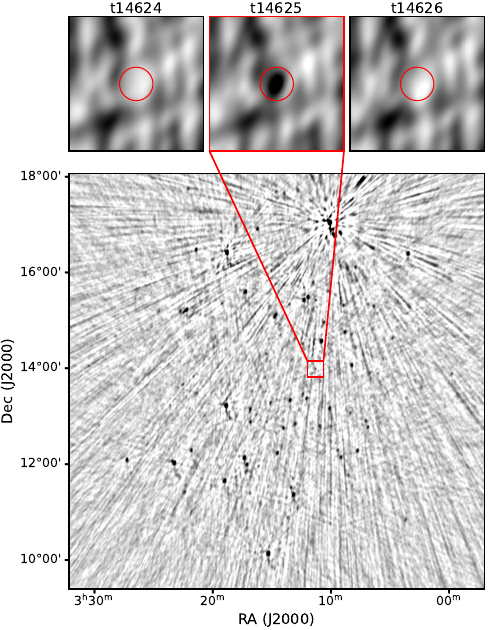}
	\includegraphics[width=\columnwidth]{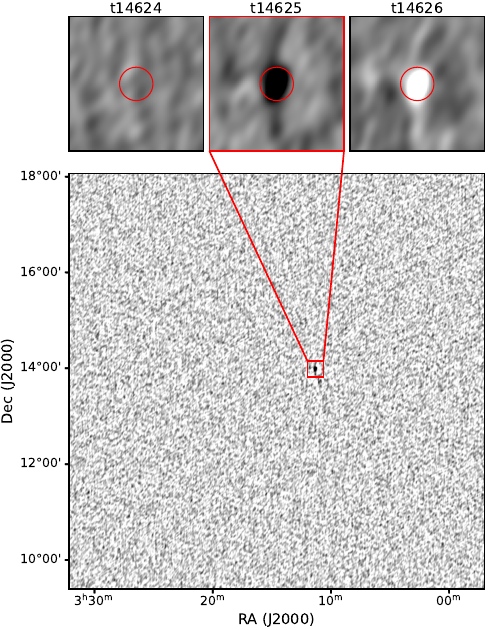}
    \caption{The bottom panels show 1-s snapshot (left) and difference (right) images of P048+14 during a PSR~J0311+1402 event. The top panel shows three zoomed-in 1-s snapshot (left) and difference (right) images, before, during and after a burst from PSR~J0311+1402. The location of PSR~J0311+1402 is indicated by a red circle. At timestep t14625, PSR~J0311+1402 is detected in the difference image with a S/N of 20.1.}
    \label{fig:J0311_detection}
\end{figure*}

\section{Discussion \& future work}
\label{sec:discussion}

\subsection{RFI environment}
\label{subsec:RFI}

The work presented in this paper is based on LoTSS observations taken between 2017 and 2022. While searching these archival observations using \texttt{DIFFLIRT}, we regularly detected RFI from satellites. Since these LoTSS observations (2017$-$2022), the low-frequency radio sky has become more and more polluted with satellite RFI, due to the rapid growth of RFI-emitting satellite constellations. Transient science is especially vulnerable to this, as transient RFI not only limits the amount of useable data, but can also mimic astrophysical transients. The method presented here might suffer from an increased false positive rate under worsened RFI conditions. An improved flagging strategy might be necessary to deal with this. We plan to investigate this with early LOFAR2.0 data. In addition to flagging, automated filtering of candidates (as opposed to post-trigger filtering during visual inspection) that are likely caused by satellites might be necessary to reduce the amount of data buffered.

\subsection{Filtering strategies}
\label{subsec:filtering_strategies}

We are planning to develop several additional filtering strategies to exclude common false positive candidates. As transients are point sources, we expect them to have the shape of the synthesised beam in a radio image. Several source finders, such as PySE \citep[Python Source Extractor,][]{carbone_pyse_2018}, filter on this. In the future, we want to investigate whether recent updates to PySE have made it fast enough to perform source finding in real-time. If this is not the case, a possibility is to run PySE only on candidate transients, to filter out candidates that deviate from the synthesised beam shape. This approach will also help with the mitigation of satellites, as their movement across the sky causes them to appear as a streak instead of a point source if they emit continuously. Another strategy to limit false positives can be to filter low quality radio images. These can be identified by their rms noise \citep[e.g.,][]{swinbank_lofar_2015}. Images whose rms noise substantially exceeds that of the observation can be rejected to avoid pursuing transient candidates produced by poor-quality data, which are unlikely to be genuine. However, bright transients and their sidelobes also increase the rms of a difference image, causing bright transients to be missed. Analysis of simulated transients shows that transients with a flux on the order of several Jy or larger typically increase the rms noise to more than $\mu + 3\sigma$ of the observation, and would thus be rejected by this rms filter. Therefore, no rms filter is used in this pipeline. A filtering strategy for bad quality data that is not based on rms is part of future work. In addition, we are exploring implementation of filters used by other transient search pipelines, such as \citet{horvath_long_2025}.

\subsection{Other facilities}
\label{subsec:other_facilities}

The method presented here is in principle applicable to other interferometric arrays. Its performance, however, depends on the ability to form sufficiently high-fidelity images on short timescales. This requires a compact, densely sampled array with sufficient instantaneous \textit{uv}-coverage. The applicability of the method will also depend on observing frequency: propagation effects in the ionosphere become increasingly severe towards lower frequencies. Therefore, this approach could be applicable to arrays like the DSA, MWA and SKA-Low. 

\section{Conclusions}
\label{sec:conclusion}

\texttt{DIFFLIRT} performs pre-processing, imaging and a second-to-minute transient search in real time, while limiting the number of false positive candidates to 2 per 8-h observation. It is capable of re-detecting both LPTs that have been discovered by LOFAR at the time of writing, and the 41-s pulsar PSR~J0311+1402. \texttt{DIFFLIRT} recovers $> 75$ per cent of simulated transients with a flux density $> 250$\,mJy in 7 $\mathrm{deg}^{2}$ around the pointing centre and with a flux density $> 4$\,Jy in 64 $\mathrm{deg}^{2}$ around the pointing centre. Typically, two sub-array pointing's will be processed independently, effectively searching a sky area of $100\,\mathrm{deg}^2$. Combined with the high time resolution (1\,s) and the large number of observing hours, thanks to the fully commensal approach, gives \texttt{DIFFLIRT} a unique position in the radio transient landscape. Detection with a low latency combined with a 5-h station data buffer allows for detailed offline processing and potential follow-up with other facilities while a source is active. 

\section*{Acknowledgements}

The authors thank Ralph Wijers, Cees Bassa, Tim Shimwell, Ziggy Pleunis and Huub Röttgering for useful discussion.

The authors after MV are listed alphabetically.
LZ developed the pipeline, carried out the main analysis, made the figures and wrote the manuscript.
AR and JWTH supervised the work.
ARO helped optimise the imaging strategy and adapted \texttt{WSClean} to work within \texttt{DP3}.
MV added imaging capabilities to \texttt{DP3} using the in-memory interface of \texttt{WSClean}. 
VNP set up and commissioned the EuroFlash cluster.
DK found the 41-s pulsar in the LOFAR data. 
All authors read, commented and gave feedback on the manuscript.

This project has received funding from the European Research Council (ERC) under the European Union’s Horizon 2020 research and innovation programme (‘QuickBlitz’; Grant agreement No. 101170284). Views and opinions expressed are however those of the author(s) only and do not necessarily reflect those of the European Union or the European Research Council. Neither the European Union nor the granting authority can be held responsible for them.

The AstroFlash research group at McGill University, University of Amsterdam, ASTRON, and JIVE is supported by: a Canada Excellence Research Chair in Transient Astrophysics (CERC-2022-00009); an Advanced Grant from the European Research Council (ERC) under the European Union’s Horizon 2020 research and innovation programme (`EuroFlash’; Grant agreement No. 101098079); an NWO-Vici grant (`AstroFlash’; VI.C.192.045); an NSERC Discovery Grant (RGPIN-2025-06681); an ERC Starting Grant (`EnviroFlash’; Grant agreement No. 101223057); and an NWO-Veni grant (VI.Veni.222.295).

This work used the Dutch national e-infrastructure with the support of the SURF Cooperative using grant no. EINF-16799.

LOFAR is the Low Frequency Array designed and constructed by ASTRON. It has observing, data processing, and data storage facilities in several countries, which are owned by various parties (each with their own funding sources), and which are collectively operated by the LOFAR ERIC under a joint scientific policy. The LOFAR resources have benefited from the following recent major funding sources: CNRS-INSU, Observatoire de Paris and Université d'Orléans, France; BMFTR, MKW-NRW, MPG, Germany; Science Foundation Ireland (SFI), Department of Business, Enterprise and Innovation (DBEI), Ireland; NWO, The Netherlands; The Science and Technology Facilities Council, UK; Ministry of Science and Higher Education, Poland; The Istituto Nazionale di Astrofisica (INAF), Italy.

This research made use of the Dutch national e-infrastructure with support of the SURF Cooperative (e-infra 180169) and the LOFAR e-infra group. The Jülich LOFAR Long Term Archive and the German LOFAR network are both coordinated and operated by the Jülich Supercomputing Centre (JSC), and computing resources on the supercomputer JUWELS at JSC were provided by the Gauss Centre for Supercomputing e.V. (grant CHTB00) through the John von Neumann Institute for Computing (NIC).

This research made use of the University of Hertfordshire high-performance computing facility and the LOFAR-UK computing facility located at the University of Hertfordshire and supported by STFC [ST/P000096/1], and of the Italian LOFAR-IT computing infrastructure supported and operated by INAF, including the resources within the PLEIADI special "LOFAR" project by USC-C of INAF, and by the Physics Department of Turin university (under an agreement with Consorzio Interuniversitario per la Fisica Spaziale) at the C3S Supercomputing Centre, Italy.

This research is part of the project LOFAR Data Valorization (LDV) [project numbers 2020.031, 2022.033, and 2024.047] of the research programme Computing Time on National Computer Facilities using SPIDER that is (co-)funded by the Dutch Research Council (NWO), hosted by SURF through the call for proposals of Computing Time on National Computer Facilities. 

In addition, AR acknowledges funding from the NWO Aspasia grant (number 015.016.033), and support through the project CORTEX (project number NWA.1160.18.316) of the research programme NWA-ORC, which is (partly) financed by the Dutch Research Council (NWO).

\section*{Data Availability}

The \texttt{DIFFLIRT} code will be made publicly available upon publication. The data products and scripts that regenerate all figures will be made available through a Zenodo reproduction package upon publication. The LoTSS data used in this paper (see Table~\ref{tab:LoTSS_fields}) is publicly available in the LTA at \url{https://lta.lofar.eu/}. 



\bibliographystyle{mnras}
\bibliography{references_v3}




\appendix

\section{pipelines}
\label{app:pipelines}

Several transient detection pipelines based on fast imaging ($\lessapprox$minute timescales) have been developed recently, targeting both archival data and real-time processing. Table~\ref{tab:pipeline_overview} contains a non-exhaustive overview of past, current and future fast-imaging transient search pipelines.

\begin{landscape}
\begin{table}
    \centering
    \caption{Non-exhaustive overview of recently developed transient detection pipelines based on fast imaging ($\sim$minute timescales).}
    \label{tab:pipeline_overview}
    \renewcommand{\arraystretch}{1.25}
    \setlength{\tabcolsep}{5pt}
    \begin{tabular}{p{16mm}p{17mm}p{20mm}p{16mm}p{20mm}p{25mm}p{23mm}p{40mm}p{32mm}}
    Pipeline / \newline survey & Facility & Central frequency & Bandwidth & Status & Search mode & Imaging timescale & Method & Reference \\ \hline
    VASTER & ASKAP & 944\,MHz \newline 1280\,MHz & 288\,MHz & Running & Commensal \newline (latency $\sim$days) & 15\,min & Model subtraction & \citet{wang_vaster_2026} \\[3pt]
    
    TRON & MeerKAT & 1284\,MHz & 856\,MHz & Running & Archival \newline (developing real-time) & 2\,s to 8\,s & Model subtraction & \citet{smirnov_mining_2025} \\[3pt]
    
    NSFRB & DSA-110 & 1.4\,GHz & 187.5\,MHz & Running & Real-time & 134\,ms to 160\,s & FFT imaging & \citet{sherman_deep_2026} \\[3pt]
    LoTSS & LOFAR & 144\,MHz & 48\,MHz & Running & Archival & 8\,s and 2\,min & Model subtraction & \citet{deruiter_transient_2024} \newline Ranguin et al. (in prep.) \\[3pt]
    
    AARTFAAC & LOFAR & 60\,MHz & 6.25\,MHz & Offline \newline (online in 2027) & Real-time & 1\,s & All-sky monitor & \citet{prasad_aartfaac_2016} \\[3pt]
    
    realfast & VLA & 1.4\,GHz \newline up to 10\,GHz  & 256\,MHz \newline up to 4.0\,GHz & Running & Commensal \newline (latency $\sim$minutes) & 1\,ms to 1\,min & Mean visibility ($\sim$seconds) subtraction and FFT imaging & \citet{law_realfast_2018} \\[3pt]
    
    Bispectrum & VLA and ATA & - & - & Offline & Archival & ms to s & Interferometric closure quantities & \citet{law_all_2012} \\[3pt]
    
    CRACO & ASKAP & 888\,MHz \newline 1368\,MHz \newline\,1633 MHz& \,240MHz & Running & Real-time & 1.7\,ms & Sky subtraction and FFT imaging & \citet{wang_craft_2025} \\[3pt]

    GPM & MWA & 200\,MHz & 30.72\,MHz & Completed & Archival & 4\,s to years & Model subtraction & \citet{hurley-walker_galactic_2026} \\[3pt]
    
    BLINK & MWA & 150\,MHz & 30.72\,MHz & Running & Archival & 20\,ms to 1\,s & FFT imaging & \citet{pietrantonio_blink_2025} \\[3pt]
    
    GLEAM-X & MWA & 86\,MHz \newline - 216\,MHz & 30.72\,MHz & Completed & Archival & 4\,s & Model subtraction & \citet{horvath_long_2025} \\[3pt]
    
    EPIC & LWA & 43\,MHz & 3.6\,MHz & Running & Real-time & 80\,ms & All-sky monitor & \citet{kent_realtime_2019} \newline \citet{krishnan_optimization_2023} \\[3pt]
    
    SKA-Low \newline prototype & AAVS2 and \newline EDA2 & 159\,MHz & 0.93\,MHz & Commissioning, \newline (online >2032) & Real-time & 2\,s & All-sky monitor & \citet{sokolowski_southernhemisphere_2021} \\[3pt]
    
    MHONGOOSE & MeerKAT & 1.417\,GHz & 3.27\,MHz & Completed & Archival & 8\,s and 128\,s & Model subtraction & \citet{fijma_new_2024} \\
    \end{tabular}
\end{table}
\end{landscape}

\section{LoTSS fields used for injection analysis}
\label{app:fields}

First, 28 LoTSS Data Release 3 fields were randomly selected and used to develop and test the pipeline \citep{shimwell_lofar_2026}. After applying the selection criteria described in Section~\ref{sec:results}, another 20 random fields were used to probe the sensitivity and recovery fraction for this method using injected transient sources. Observation metadata of all observations can be found at \url{https://lofar-surveys.org/observations.html}.

\begin{table}
    \centering
    \caption{LoTSS fields used in this work. Left: fields used for pipeline development and testing. Right: fields used for injection and candidate rate analysis.}
    \label{tab:LoTSS_fields}
    \begin{tabular}[t]{ll}
    \multicolumn{2}{c}{Development \& testing} \\ \hline
    Pointing & Observation ID \\ \hline
    P000+23 & L689778 \\
    P005+23 & L689780 \\
    P026+34 & L565293 \\
    P150+30 & L659874 \\
    P339+28 & L542099 \\
    P310+15 & L861222 \\
    P310+15 & L860514 \\
    P310+15 & L860500 \\
    P044+59 & L544365 \\
    P039+59 & L839500 \\
    P37Hetdex15 & L746768 \\
    P327+38 & L746850 \\
    P274+33 & L731999 \\
    P258+43 & L758267 \\
    P234+32 & L758255 \\
    P000+13 & L761775 \\
    P011+41 & L761829 \\
    P191+32 & L700495 \\
    P217+70 & L814206 \\
    P233+35 & L667526 \\
    P108+62 & L716902 \\
    P213+47 & L340808 \\
    P155+32 & L672398 \\
    P288+13 & L788550 \\
    P292+15 & L789860 \\
    P282+00 & L693765 \\
    P293+20 & L692004 \\
    P293+23 & L845852 \\
    \end{tabular}
    \quad
    \begin{tabular}[t]{ll}
    \multicolumn{2}{c}{Injection \& candidate rate} \\ \hline
    Pointing & Observation ID \\ \hline
    P265+40 & L719932 \\
    P248+28 & L721990 \\
    P113+24 & L765157 \\
    P309+30 & L602210 \\
    P193+80 & L841878 \\
    P141+37 & L641677 \\
    P014+39 & L631989 \\
    P238+40 & L798470 \\
    P117+17 & L695009 \\
    P120+64 & L767903 \\
    P190+37 & L700493 \\
    P117+19 & L798662 \\
    P229+37 & L707788 \\
    P248+35 & L709192 \\
    P141+47 & L643325 \\
    P021+19 & L690060 \\
    P053+26 & L800350 \\
    P152+22 & L728723 \\
    P164+55 & L801366 \\
    P251+45 & L721962 \\
    \end{tabular}
\end{table}

\begin{figure*}
	\includegraphics[width=\textwidth]{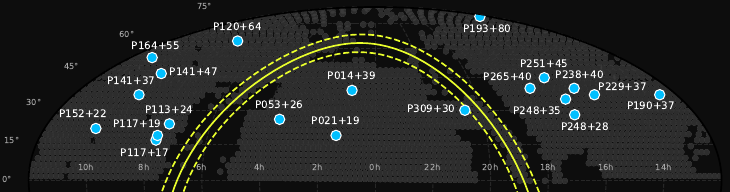}
    \caption{Sky map of LoTSS fields used in the injection and candidate rate analysis. Section~\ref{sec:results} describes the selection criteria for the sample used. Grey dots show all available LoTSS fields, blue dots show fields used in the analysis. The yellow solid and dashed lines indicate the Galactic plane $\pm\ 5^{\circ}$.}
    \label{fig:LoTSS_fields}
\end{figure*}


\bsp	
\label{lastpage}
\end{document}